\documentclass[journal]{IEEEtran}

\usepackage{cite}
\usepackage{amsthm}
\usepackage{bm}
\usepackage{amsmath,amssymb,amsfonts}
\usepackage{mathtools}
\usepackage{algorithm,algorithmic}
\usepackage{makecell}
\usepackage{array}
\usepackage{etoolbox}
\usepackage{blindtext}
\usepackage{stfloats} 
\usepackage{scalerel,stackengine}

\usepackage{mathrsfs}
\usepackage{listings}
\usepackage{booktabs}
\usepackage[acronym,shortcuts]{glossaries}

\usepackage[caption=false,font=footnotesize]{subfig}
\usepackage[dvipsnames]{xcolor}

\newcommand{\ba}{\begin{array}}
\newcommand{\ea}{\end{array}}
\newcommand{\be}{\begin{displaymath}}
\newcommand{\ee}{\end{displaymath}}
\newcommand{\ben}{\begin{equation}}
\newcommand{\een}{\end{equation}}
\newcommand{\bena}{\begin{eqnarray}}
\newcommand{\eena}{\end{eqnarray}}
\newcommand{\beqa}{\begin{eqnarray*}}
\newcommand{\enqa}{\end{eqnarray*}}

\newcommand{\bc}{\begin{center}}
\newcommand{\ec}{\end{center}}
\newcommand{\bi}{\begin{itemize}}
\newcommand{\ei}{\end{itemize}}
\newcommand{\benu}{\begin{enumerate}}
\newcommand{\eenu}{\end{enumerate}}
\newcommand{\bdes}{\begin{description}}
\newcommand{\edes}{\end{description}}
\newcommand{\bt}{\begin{tabular}}
\newcommand{\et}{\end{tabular}}

\newcommand \zetabf{\boldsymbol{\zeta}}

\newcommand \mubf{\boldsymbol{\mu}}

\newcommand \dbf{{\bf d}}
\newcommand \ebf{{\bf e}}
\newcommand \fbf{{\bf f}}
\newcommand \gbf{{\bf g}}

\newcommand \pbf{{\bf p}}

\newcommand \ubf{{\bf u}}
\newcommand \vbf{{\bf v}}

\newcommand \xbf{{\bf x}}
\newcommand \ybf{{\bf y}}
\newcommand \zbf{{\bf z}}

\newcommand \Abf{{\bf A}}

\newcommand{\circlambda}{\mbox{$\Lambda$
             \kern-.85em\raise1.5ex
             \hbox{$\scriptstyle{\circ}$}}\,}

\newtheorem{proposition}{Proposition}

\makeatletter
\newcommand{\ALOOP}[1]{\ALC@it\algorithmicloop\ #1%
	\begin{ALC@loop}}
	\newcommand{\ENDALOOP}{\end{ALC@loop}\ALC@it\algorithmicendloop}

\makeatother



\usepackage{scalerel}
\usepackage{tikz}
\usetikzlibrary{svg.path}

\definecolor{orcidlogocol}{HTML}{A6CE39}
\tikzset{
  orcidlogo/.pic={
    \fill[orcidlogocol] svg{M256,128c0,70.7-57.3,128-128,128C57.3,256,0,198.7,0,128C0,57.3,57.3,0,128,0C198.7,0,256,57.3,256,128z};
    \fill[white] svg{M86.3,186.2H70.9V79.1h15.4v48.4V186.2z}
                 svg{M108.9,79.1h41.6c39.6,0,57,28.3,57,53.6c0,27.5-21.5,53.6-56.8,53.6h-41.8V79.1z M124.3,172.4h24.5c34.9,0,42.9-26.5,42.9-39.7c0-21.5-13.7-39.7-43.7-39.7h-23.7V172.4z}
                 svg{M88.7,56.8c0,5.5-4.5,10.1-10.1,10.1c-5.6,0-10.1-4.6-10.1-10.1c0-5.6,4.5-10.1,10.1-10.1C84.2,46.7,88.7,51.3,88.7,56.8z};
  }
}

\newcommand\orcidicon[1]{\href{https://orcid.org/#1}{\mbox{\scalerel*{
\begin{tikzpicture}[yscale=-1,transform shape]
\pic{orcidlogo};
\end{tikzpicture}
}{|}}}}

\definecolor{darkgreen}{RGB}{0,100,0}    
\definecolor{darkblue}{RGB}{0,0,139}    
\definecolor{darkred}{rgb}{0.55, 0.0, 0.0}
\usepackage[colorlinks=true,
            urlcolor=blue,
            citecolor=red,
            linkcolor=blue]{hyperref}
\newcommand{\steplabel}[2]{\textit{\textcolor{blue}{#1)} #2}}

\newacronym{6G}{6G}{sixth-generation}
\newacronym{ISAC}{ISAC}{Integrated sensing and communication}
\newacronym{PLS}{PLS}{Physical layer security}
\newacronym{GLRT}{GLRT}{generalized likelihood ratio test}
\newacronym{CFAR}{CFAR}{constant false alarm rate}
\newacronym{GPS}{GPS}{Global Positioning System}
\newacronym{V2X}{V2X}{vehicle-to-everything}
\newacronym{RIS}{RIS}{reconfigurable intelligent surface}
\newacronym{BSs}{BSs}{base stations}
\newacronym{BS}{BS}{base station}
\newacronym{MF}{MF}{matched-filter}
\newacronym{MLE}{MLE}{maximum-likelihood estimate}
\newacronym{AWGN}{AWGN}{additive white Gaussian noise}
\newacronym{LoS}{LoS}{line-of-sight}
\newacronym{FC}{FC}{fusion center}
\newacronym{FA}{FA}{false-alarm}
\newacronym{FIM}{Fisher Information Matrix}{Fisher Information Matrix}
\newacronym{CRB}{CRB}{Cramér–Rao bound}
\newacronym{DD}{DD}{delay--Doppler}
\newacronym{CUT}{CUT}{cell under test}
\newacronym{DP}{DP}{detection probability}
\newacronym{RCS}{RCS}{radar cross section}
\newacronym{AoA}{AoA}{angle-of-arrival}
\newacronym{CA-CFAR}{CA-CFAR}{cell-averaging constant false-alarm rate}
\newacronym{ULA}{ULA}{uniform linear array}
\newacronym{OFDM}{OFDM}{orthogonal frequency-division multiplexing}
\newacronym{QPSK}{QPSK}{quadrature phase shift keying}
\newacronym{SNR}{SNR}{signal-to-noise ratio}
\newacronym{ROC}{ROC}{receiver operating characteristic}

\begin{document}
\title{Spoofing Detection in Cooperative Multistatic ISAC \\ via Delay--Doppler Geometric Consistency}

\author{
Azadeh Tabeshnezhad\textsuperscript{\orcidicon{0000-0003-0140-0076}},~\IEEEmembership{Member,~IEEE}, 
Milad Tatar Mamaghani\textsuperscript{\orcidicon{0000-0002-3953-7230}},
A. Lee Swindlehurst\textsuperscript{\orcidicon{0000-0002-0521-3107}},~\IEEEmembership{Life Fellow,~IEEE},
Tommy Svensson\textsuperscript{\orcidicon{0000-0002-2579-9002}},~\IEEEmembership{Senior Member,~IEEE}, and
Erik Ström\textsuperscript{\orcidicon{0000-0002-3084-7232}},~\IEEEmembership{Fellow,~IEEE}
 \thanks{This work was supported in part by the ROBUST-6G project through the Smart Networks and Services Joint Undertaking (SNS JU) under the European Union's Horizon Europe research and innovation programme, Grant Agreement No. 101139068, and in part by the U.S. National Science Foundation under grant CCF-2322191.}
 \thanks{Azadeh Tabeshnezhad, Tommy Svensson, and Erik Ström are with the Department of Electrical Engineering, Chalmers University of Technology, 412 96 Gothenburg, Sweden (e-mail: azadeh.tabeshnezhad@chalmers.se; tommy.svensson@chalmers.se; erik.strom@chalmers.se).}
 \thanks{M. Tatar Mamaghani resides in Sydney, NSW 2000, Australia (e-mail: milad.tatarmamaghani@gmail.com).}
 \thanks{A. Lee Swindlehurst is with the Department of Electrical Engineering \& Computer Science, University of California, Irvine, CA 92697, USA (e-mail: \href{mailto:swindle@uci.edu}{\textcolor{black}{swindle@uci.edu}}).}
 }

\maketitle

\begin{abstract}
Integrated sensing and communication (ISAC) is a key technology for sixth-generation (6G) networks, enabling communication and sensing within a unified system. However, the sensing functionality of ISAC systems is vulnerable to malicious attacks. In this paper, we study replay spoofing in a downlink cooperative multistatic ISAC system, where a spoofer retransmits the received ISAC waveform with an artificial delay and frequency shift to create a false target. Since the same delay--Doppler (DD) offsets apply across receivers, the resulting DD measurements generally cannot be explained by a single physical position and velocity. We therefore propose a cooperative detector that estimates DD pairs at each receiver and evaluates their consistency with a common physical position and velocity using a threshold calibrated for a prescribed false-alarm (FA) probability. Nevertheless, certain combinations of spoofer positions and artificial DD offsets can produce nearly consistent measurements whose inconsistency score remains below the threshold, creating geometric blind zones. A first-order Taylor analysis characterizes these blind zones and the maximum distance between the spoofer and the apparent target. Numerical results show that joint DD processing achieves higher spoofing detection probability than delay-only or Doppler-only processing. The results further demonstrate that additional cooperating receivers improve detection performance, while receiver placement with greater angular diversity can reduce geometric blind zones.
\end{abstract}


\section{Introduction} \label{sec:intro}

\IEEEPARstart{I}{ntegrated} sensing and communication (\acs{ISAC})\glsunset{ISAC} is expected to play a key role in \ac{6G} wireless networks, enabling wireless systems to support both data transmission and environmental sensing through shared spectrum, hardware, and waveforms~\cite{Liu2022ISAC}.  Depending on the locations of the transmitting and receiving nodes, sensing can be performed in different configurations. In monostatic sensing, the same node transmits the signal and receives its echoes, whereas multistatic sensing uses spatially distributed receivers to observe echoes of a common transmission. The expected dense deployment of base stations and access points in \ac{6G} provides opportunities for such cooperation~\cite{Hao2025}, allowing measurements from multiple receivers to be combined at a \ac{FC}. The resulting combined measurements from spatially distributed receivers can improve target detection and localization~\cite{Haimovich2008} and are expected to support safety-critical services such as intelligent transportation, industrial automation, and security monitoring.

The reliability of these applications depends on both secure communications and trustworthy sensing. Previous \ac{ISAC} security studies have mainly addressed the leakage of confidential communication data, since the \ac{ISAC} waveform that carries these data can be intercepted by eavesdroppers, including malicious sensing targets illuminated by the waveform~\cite{Su2021Secure, Azadeh2026Robust, Matsumine2025PLS, Mamaghani2025Securing}, as well as interference and jamming for uplink communication~\cite{Azadeh2026Jammer}. Beyond these attacks, sensing is also vulnerable to spoofing attacks that create false target measurements. Similar to repeater jamming in radar~\cite{Calatrava2026}, a replay spoofer captures the \ac{ISAC} waveform, applies an artificial delay and frequency shift, and retransmits it. As the replay retains the legitimate waveform, it benefits from the full \ac{MF} processing gain and produces a \ac{DD} peak that can resemble a legitimate target echo at an individual receiver. 
The spoofer can select the artificial delay and frequency shift to position this peak at any delay larger than that of its own propagation path and at an arbitrary Doppler frequency. Such spoofing attacks can mislead target sensing estimators, localization, and subsequent decisions.

However, measurements from multiple receivers provide additional information to distinguish a replay from a physical target. The delays and Doppler shifts of a physical scatterer measured at different receivers are geometrically consistent with a common position and velocity. In contrast, a replay spoofer introduces an artificial delay and frequency shift, which can produce measurements that in general cannot be explained by a single physical position and velocity. The communication function also plays an important role in both the attack and its detection. Since the transmitted data are unknown to the spoofer in advance, it must receive the waveform before replaying it. This introduces a positive delay, causing the false target to appear at a larger bistatic range than the spoofer at every receiver. However, the transmitted data are known to the network, allowing the \ac{FC} to apply an \ac{MF} to the observations from all receivers using the complete sensing and communication waveform. Together, these properties motivate exploiting the geometric consistency of measurements across cooperating receivers to detect replay-generated false targets.

\begin{table}[t]
\caption{Comparison With Related Methods}
\label{tab:related}
\centering
\fontsize{7.5pt}{8.5pt}\selectfont
\setlength{\tabcolsep}{0.8pt}
\renewcommand{\arraystretch}{0.85}
\begin{tabular*}{0.97\columnwidth}{@{\extracolsep{\fill}}llcccccc@{}}
\toprule
Ref. & Method & ISAC & Multi- & \multicolumn{2}{c}{Detection inputs} & Blind-zone & Max. \\
 & & & Rx & Delay & Doppler & analysis & displ. \\
\midrule
\cite{Zhao2015} & Echo correlation & -- & \checkmark & -- & -- & -- & -- \\
\cite{Yao2026} & Info.\ geometry & -- & \checkmark & \checkmark & \checkmark & -- & -- \\
\cite{Ali2025} & CRB analysis & \checkmark & \checkmark & -- & -- & -- & -- \\
\cite{Iqbal2026} & Dual correlation & \checkmark & -- & -- & -- & -- & -- \\
\cite{Wang2026} & Beam consistency & \checkmark & -- & \checkmark & \checkmark & -- & -- \\
\cite{Li2024} & Velocity test & -- & \checkmark & -- & \checkmark & -- & -- \\
\cite{Lou2026} & Low-rank model & -- & \checkmark & -- & -- & -- & -- \\
\cite{LiW2026} & Range ellipses & -- & \checkmark & \checkmark & -- & -- & -- \\
\cite{Huang2019} & Position test & -- & \checkmark & \checkmark & -- & -- & -- \\
\midrule
\textbf{Proposed} & \textbf{DD consistency} & \checkmark & \checkmark & \checkmark & \checkmark & \checkmark & \checkmark \\
\bottomrule
\end{tabular*}
\end{table}

\subsection{Related Work} \label{sec:related}
Spoofing attacks in the form of deception jamming have long been studied in radar systems, where false echoes are generated to mislead target detection and tracking. The prevention, detection, and mitigation of radar deception techniques have been surveyed in~\cite{Calatrava2026}. In multistatic radar, spatially distributed receivers provide additional information for distinguishing physical and false targets. Previous studies have considered cross-receiver signal correlation~\cite{Zhao2015} and joint range--velocity consistency across radars~\cite{Yao2026}. In addition, \cite{Wang2024IRS} investigated a \ac{RIS}-aided radar spoofing strategy that suppresses the true target echo while creating deceptive \ac{AoA} information.

Physical-layer spoofing detection has also been investigated in wireless networks, mainly to distinguish legitimate transmitters from impersonating attackers. In~\cite{Yang2013}, multiple spoofing attackers were detected and localized using the spatial correlation of received signal strength. In~\cite{Xiao2016}, reinforcement learning was used to adjust authentication thresholds based on radio channel information, while \cite{Skaperas2026} analyzed \ac{AoA}-based authentication under spoofing. In~\cite{Psiaki2016GNSS}, spoofing attacks on satellite navigation systems and methods for their detection were reviewed. For vehicular networks, \cite{Krayani2023} proposed a joint \ac{GPS} spoofing and jamming detection method using the consistency between radio signals and vehicle trajectories. These methods primarily examine transmitter authenticity, whereas sensing spoofing can generate false target echoes using a replay of the legitimate waveform.

More recently, spoofing has been investigated in \ac{ISAC} systems. In~\cite{Ali2025}, the effect of spoofing on localization accuracy in cooperative \ac{ISAC} networks was analyzed using the mismatched \ac{CRB}. In~\cite{Bartoletti2026}, a blind replay attack on \ac{ISAC} systems using \ac{OFDM} was demonstrated on a 5G testbed, where false targets are created by replaying the received frames with a delay and a frequency shift. In~\cite{Li2025}, a precoding method was proposed against pilot spoofing, while \cite{Shui2025} studied the effect of spoofing on sensing safety in vehicular \ac{ISAC} networks. More closely related to sensing spoofing detection, \cite{Iqbal2026} proposed a dual correlation-based method using sensing and communication signals. In~\cite{Wang2026}, spatial--temporal beam spoofing was detected by checking the physical consistency of angle, delay, and Doppler measurements at an \ac{ISAC} receiver.

Although spoofing and jamming have been widely studied in conventional wireless and radar systems, replay-based sensing spoofing in multistatic \ac{ISAC} has received limited attention. Table~\ref{tab:related} compares our method with existing \ac{ISAC} and multistatic radar approaches based on echo correlation~\cite{Zhao2015}, velocity discrimination~\cite{Li2024}, signal separation~\cite{Lou2026}, and range-based positioning~\cite{LiW2026}. The closest works discriminate false targets in multistatic radar using range and angle measurements~\cite{Huang2019} and position and velocity information~\cite{Yao2026}. In contrast, we use \ac{DD} measurements of single-antenna receivers without prior knowledge of peak associations, demonstrate replay detection with offsets below the nominal \ac{DD} resolutions, and characterize the geometric blind zones and the largest false-target displacement.

\subsection{Our Contributions}\label{sec:contrib}
The primary contributions of the paper are as follows:

\begin{itemize}
  \item We model a cooperative multistatic ISAC system under a replay attack, in which the receivers forward their observations to an \ac{FC} for \ac{MF} processing, and formulate replay detection as a binary hypothesis test.
   
    \item We analyze how a single-antenna replay spoofer, which applies a common artificial delay and frequency shift to the received waveform, affects the \ac{DD} measurements across receivers. We show that these measurements generally cannot be explained by a common physical position and velocity, except in geometric blind zones.

   \item We propose a cooperative detector that considers all possible cross-receiver peak associations and estimates a common position and velocity for each component from its \ac{DD} measurements. We establish the minimum number of receivers required for the consistency test and calibrate the detection threshold for a given \ac{FA} probability.

    \item We derive a first-order Taylor approximation to explain geometric blind zones and to approximate the largest distance between the spoofer and an undetected false target. We further investigate the impact of receiver placement and show numerically that receivers with greater angular diversity reduce the blind zones.
\end{itemize}

\subsection{Organization and Notation} \label{sec:notation}

The paper is organized as follows. Section~\ref{sec:model} presents the system and signal models. Section~\ref{sec:problem} formulates the binary spoofing detection problem and explains the detection principle in the noiseless case. Section~\ref{sec:method} describes the proposed detection method for noisy measurements, and Section~\ref{sec:blind} analyzes its geometric blind zones. Section~\ref{sec:results} provides numerical results, and Section~\ref{sec:conclusion} concludes the paper.

\textit{Notation}: Italicized letters denote scalars, and boldface lowercase and uppercase letters denote vectors and matrices, respectively. The notation $|\mathcal{S}|$ denotes the cardinality of set $\mathcal{S}$; otherwise $|\cdot|$ is the absolute value of a scalar. The operators $(\cdot)^\top$, $(\cdot)^*$, $(\cdot)^H$, and $(\cdot)^\dagger$ denote transpose, complex conjugation, Hermitian transpose, and pseudo-inverse, respectively, and $j=\sqrt{-1}$. The Euclidean norm of vector $\xbf$ is denoted by $\|\xbf\|$. The spaces of $N$-dimensional real- and complex-valued vectors are denoted by $\mathbb{R}^{N}$ and $\mathbb{C}^{N}$, respectively. A circular complex Gaussian distribution with mean $\mubf$ and covariance ${\bf C}$ is indicated by $\mathcal{CN}(\boldsymbol{\mu},{\bf C})$. The largest eigenvalue of a symmetric matrix is denoted by $\lambda_{\max}(\cdot)$, and $\triangleq$ denotes equality by definition. The expectation and real part are denoted by $\mathbb{E}\{\cdot\}$ and $\Re\{\cdot\}$, respectively. The identity and all-zero matrices are denoted by $\mathbf{I}$ and $\mathbf{0}$, respectively. The notation $\mathbf{A}\succeq\mathbf{0}$ ($\mathbf{A}\succ\mathbf{0}$) denotes a positive semidefinite (definite) matrix, and $\mathbf{A}^{-1/2}$ denotes the inverse of its symmetric square root.

\section{System Model} \label{sec:model}
\begin{figure}[t]
    \centering
    \includegraphics[width=1\linewidth]{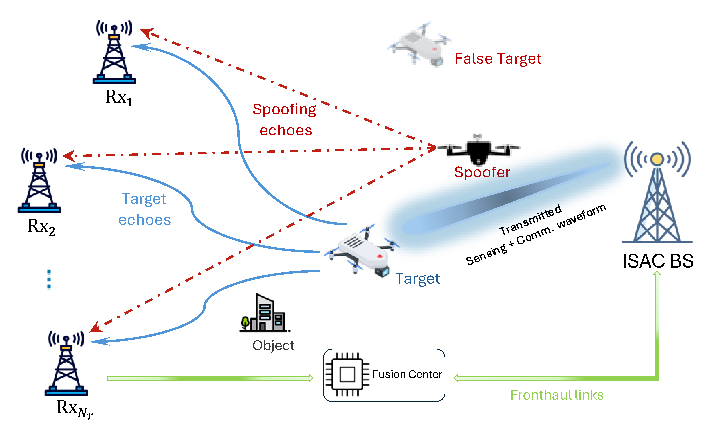}
    \caption{Illustration of the considered cooperative multistatic ISAC system.}
    \label{fig:system_model}
\end{figure}

We consider a multistatic \ac{ISAC} system composed of a \ac{BS} equipped with an $N_t$-element array and $N_r$ spatially distributed cooperating single-antenna receivers, as illustrated in Fig.~\ref{fig:system_model}. The \ac{BS} transmits a beamformed sensing and communication signal over $L$ \ac{OFDM} symbols, each of duration $T_s$. Each \ac{OFDM} symbol combines a known sensing sequence with communication data. Assuming that the sensing target is also the intended communication user, the \ac{BS} transmits a joint sensing and communication beam. The transmitted signal during symbol $\ell=0,\ldots,L-1$ is expressed as
\begin{equation}
{\bf x}_\ell(\varsigma)={\bf w}\,s_\ell(\varsigma),\qquad s_\ell(\varsigma)=x_{\text{s},\ell}(\varsigma)+x_{\text{c},\ell}(\varsigma),
\label{eq:x}
\end{equation}
where ${\bf w}\in\mathbb{C}^{N_t\times1}$ is the joint sensing and communication beamforming vector with $\|{\bf w}\|=1$, and $x_{\text{s},\ell}(\varsigma)$ and $x_{\text{c},\ell}(\varsigma)$ are the sensing and communication waveforms, respectively. The global time is $t=\ell T_s+\varsigma$, where $\varsigma\in[0,T_s)$ denotes the fast time within symbol $\ell$, and $\ell$ is the slow time index.

The receivers forward their observations to the \ac{FC} through fronthaul links~\cite{Madapatha2020}. The transmitted sensing and communication waveforms are assumed to be available at the \ac{FC}, allowing the \ac{FC} to apply the \ac{MF} to both the sensing and communication components rather than treating the communication component as unknown interference to the \ac{DD} estimates. We assume that, besides the sensing target, the environment may contain other physical objects that generate reflections (e.g., clutter). Thus, in our spoofing hypothesis test, we determine the presence of a spoofer by analyzing the strongest detected scatterer other than the target. The \ac{BS} and the $N_r$ cooperating receivers are static, with positions $\pbf_b\in\mathbb{R}^3$ and $\pbf_n\in\mathbb{R}^3$, $n=1,\ldots,N_r$, respectively. The target, environmental scatterer (referred to as the ``object''), and spoofer are located at $\pbf_u$, $\pbf_o$, and $\pbf_s\in\mathbb{R}^3$, respectively, and move with constant velocities $\vbf_u,\vbf_o,\vbf_s\in\mathbb{R}^3$. 

When present, the malicious single-antenna spoofer receives the transmitted sensing and communication waveform, applies an artificial delay $\tau_z$ and frequency shift $f_z$, and retransmits the signal in an attempt to create a false target at a different location than the actual target. The spoofer is assumed to know the locations of the BS and the receivers. 

\subsection{Transmitted ISAC Waveform}
The shared sensing and communication waveform uses \ac{OFDM} with $N$ orthogonal subcarriers spanning a bandwidth $B$. Each \ac{OFDM} symbol consists of a useful interval of duration $T_u=N/B$ and a cyclic
prefix of duration $T_{\mathrm{CP}}$, giving $T_s=T_u+T_{\mathrm{CP}}$. The cyclic prefix duration is chosen to satisfy $T_{\mathrm{CP}}\geq\tau_{\max}$, where $\tau_{\max}$ denotes the maximum BS–scatterer–receiver perceived propagation delay over the search region $\mathcal{P}$ and all receivers, measured from the start of the transmitted \ac{OFDM} symbol, which serves as the common timing reference of the synchronized receivers. The known sensing sequence is superimposed by the \ac{BS} on the communication data on the same \ac{OFDM} subcarriers. The resulting waveform is expressed as
\begin{equation}
s_\ell(\varsigma)=\frac{1}{\sqrt{NT_u}}\sum_{m=0}^{N-1}
\underbrace{\left(X_{\mathrm{s},m}+X_{\mathrm{c},\ell,m}\right)}_{\substack{\text{Sensing sequence}\\
+\text{communication data}}}e^{j2\pi\nu_m(\varsigma-T_{\mathrm{CP}})},
\label{eq:ofdm_waveform}
\end{equation}
where $0\leq\varsigma<T_s$ and $\nu_m=(m-N/2)B/N$ denotes the baseband frequency of subcarrier $m$. The sensing and communication coefficients are $X_{\mathrm{s},m}=\sqrt{\rho}\,e^{j\theta_m}$ and
$X_{\mathrm{c},\ell,m}=\sqrt{1-\rho}\,D_{\ell,m}$, respectively, where $0<\rho<1$ is the fraction of the transmit power allocated to sensing, $\theta_m$ is a known deterministic phase, and $D_{\ell,m}$ denotes the communication data symbol on subcarrier $m$ during symbol $\ell$. The data symbols are independent and identically distributed across subcarriers and symbols, with zero mean, unit average power, and a proper distribution, i.e., ${\mathbb{E}\{D_{\ell,m}\}=\mathbb{E}\{D_{\ell,m}^2\}=0}$ and ${\mathbb{E}\{|D_{\ell,m}|^2\}=1}$. The sensing sequence remains identical across symbols, while the communication data vary across symbols. Both components share the cyclic prefix, and the combined waveform has unit average energy over the useful \ac{OFDM} symbol, averaged over the communication data.

We assume perfect time and frequency synchronization among the \ac{BS}, receivers, and \ac{FC}, with errors negligible relative to the \ac{DD} resolutions $1/B$ and $1/(LT_s)$.
\subsection{Received Signal Model}

The \ac{OFDM} symbols collected at receiver $n$ over $L$ symbols are combined in the vector
$\ybf_n(\varsigma)=[y_{n,0}(\varsigma),\ldots, y_{n,L-1}(\varsigma)]^\top\in\mathbb{C}^{L\times1}$,
where $y_{n,\ell}(\varsigma)$ denotes the received signal during symbol $\ell$ and fast time $\varsigma$, with $T_{\mathrm{CP}}\leq\varsigma<T_s$ after the cyclic prefix is removed. The received signal vector is modeled as
\begin{equation}
\ybf_n(\varsigma)=
\begin{cases}
\ybf_{u,n}(\varsigma)+\ybf_{o,n}(\varsigma)+\zbf_n(\varsigma), & \mathcal{H}_0,\\
\ybf_{u,n}(\varsigma)+\ybf_{s,n}(\varsigma)+\ybf_{p,n}(\varsigma)+\zbf_n(\varsigma), & \mathcal{H}_1,
\end{cases}
\label{eq:received_signal}
\end{equation}
where $\mathcal{H}_0$ and $\mathcal{H}_1$ denote the absence and presence of a
spoofer, respectively. $\ybf_{u,n}(\varsigma)$ and $\ybf_{o,n}(\varsigma)$ denote the received reflections of the transmitted signal $\xbf_\ell(\varsigma)$ from the target and the object, respectively. $\ybf_{s,n}(\varsigma)$ is the received replay of $\xbf_\ell(\varsigma)$ retransmitted by the spoofer, $\ybf_{p,n}(\varsigma)$ is the received passive reflection of $\xbf_\ell(\varsigma)$ from the spoofer platform, and $\zbf_n(\varsigma)$ is \ac{AWGN} at the receiver. All terms in \eqref{eq:received_signal} belong to $\mathbb{C}^{L\times1}$. For simplicity, we assume that the spoofer achieves perfect reception of $\xbf_\ell(\varsigma)$ before replaying.

The \ac{FC} correlates the received signal with the known waveform $s_\ell(\varsigma)$ over the useful window of each symbol. The \ac{DD} \ac{MF} output (cross-ambiguity function) at receiver $n$ is
\begin{equation}
\chi_n(\tau,f)\triangleq \sum_{\ell=0}^{L-1}e^{-j2\pi f\ell T_s}
\int_{T_{\mathrm{CP}}}^{T_s} y_{n,\ell}(\varsigma)s_\ell^*(\varsigma-\tau)\,d\varsigma,
\label{eq:mf}
\end{equation}
where $\tau\in[0,T_{\mathrm{CP}}]$ and $f$ denote the candidate delay and Doppler frequency.
For an echo $\alpha s_\ell(\varsigma-\tau') e^{j2\pi f'\ell T_s}$ with $0\leq\tau'\leq T_{\mathrm{CP}}$,
the orthogonality of the subcarriers over the useful symbol duration reduces \eqref{eq:mf} to $\alpha\mathcal{A}(\tau-\tau',f-f')$, where
\begin{align}
\mathcal{A}(\tau,f)={}&\frac{1}{N}
\sum_{\ell=0}^{L-1}\sum_{m=0}^{N-1}|X_{\mathrm{s},m}+X_{\mathrm{c},\ell,m}|^2
e^{j2\pi(\nu_m\tau-f\ell T_s)} \nonumber\\
={}&\underbrace{\frac{1}{N}\sum_{\ell=0}^{L-1}\sum_{m=0}^{N-1}
e^{j2\pi(\nu_m\tau-f\ell T_s)}}_{\mathcal{A}_0(\tau,f)} \nonumber\\
&+\underbrace{\frac{2}{N} \sum_{\ell=0}^{L-1}\sum_{m=0}^{N-1}\Re
\left\{X_{\mathrm{s},m}X_{\mathrm{c},\ell,m}^*\right\}e^{j2\pi(\nu_m\tau-f\ell T_s)}}_{\mathcal{A}_{\mathrm{sc}}(\tau,f)} \nonumber\\
&+\underbrace{\frac{1-\rho}{N} \sum_{\ell=0}^{L-1}\sum_{m=0}^{N-1}\left(|D_{\ell,m}|^2-1\right)e^{j2\pi(\nu_m\tau-f\ell T_s)}}_{\mathcal{A}_{\mathrm{c}}(\tau,f)}.
\label{eq:ambiguity}
\end{align}
The function $\mathcal{A}(\tau,f)$ is the ambiguity function of the complete transmitted \ac{ISAC} waveform. Since $|X_{\mathrm{s},m}|^2+|X_{\mathrm{c},\ell,m}|^2=1+(1-\rho)(|D_{\ell,m}|^2-1)$, the first term, $\mathcal{A}_0(\tau,f)$, is independent of $\rho$, the sensing phases, and the communication data. The second term, $\mathcal{A}_{\mathrm{sc}}(\tau,f)$, represents the cross contribution between sensing and communication, and the third term, $\mathcal{A}_{\mathrm{c}}(\tau,f)$, results from the power variations of the data symbols and vanishes when ${|D_{\ell,m}|=1}$. Since the communication symbols are independent, zero-mean, and proper with unit average power, ${\mathbb{E}\{\Re\{X_{\mathrm{s},m}X_{\mathrm{c},\ell,m}^*\}\}=0}$ and $\mathbb{E}\{(\Re\{X_{\mathrm{s},m}X_{\mathrm{c},\ell,m}^*\})^2\}=\rho(1-\rho)/2$, regardless of $\theta_m$. Thus, $\mathcal{A}_{\mathrm{sc}}(\tau,f)$ has zero mean, and the cross products involving distinct indices $(\ell,m)$ vanish in expectation, leaving $NL$ terms in its mean power:
\begin{align*}
\mathbb{E}\{|\mathcal{A}_{\mathrm{sc}}(\tau,f)|^2\}
&=\frac{4}{N^2}\sum_{\ell=0}^{L-1}\sum_{m=0}^{N-1}
\mathbb{E}\left\{\left(\Re
\left\{X_{\mathrm{s},m}X_{\mathrm{c},\ell,m}^*\right\}\right)^2\right\}\\
&=\frac{2\rho(1-\rho)L}{N}.
\end{align*}
This holds at every $(\tau,f)$ and reduces to $L/(2N)$ when $\rho=1/2$. Similarly, $\mathcal{A}_{\mathrm{c}}(\tau,f)$ has zero mean and mean power
\begin{equation*}
\mathbb{E}\{|\mathcal{A}_{\mathrm{c}}(\tau,f)|^2\}=\frac{(1-\rho)^2\left(\mathbb{E}\{|D_{\ell,m}|^4\}-1\right)L}{N},
\end{equation*}
which does not exceed $\mathbb{E}\{|\mathcal{A}_{\mathrm{sc}}(\tau,f)|^2\}$ when $\mathbb{E}\{|D_{\ell,m}|^4\}\leq(1+\rho)/(1-\rho)$. Relative to the squared peak ${|\mathcal{A}_0(0,0)|^2=L^2}$, the mean power of $\mathcal{A}_{\mathrm{sc}}(\tau,f)$ is ${2\rho(1-\rho)/(NL)\leq 1/(2NL)}$. Therefore, when an echo has a post-\ac{MF} \ac{SNR} below $NL/(2\rho(1-\rho))$, the cross contribution is, on average, weaker than the post-\ac{MF} noise, and so is $\mathcal{A}_{\mathrm{c}}(\tau,f)$ under the above condition.

\subsection{Target and Object Echo Signal Model} \label{sec:target}

The echoes from the target and object at receiver $n$ over symbol $\ell$ are respectively expressed as
\begin{align}
y_{u,n,\ell}(\varsigma)&=\alpha_{u,n}s_\ell(\varsigma-\tau_{u,n}) e^{j2\pi f_{u,n}\ell T_s},
\label{eq:target_echo}\\
y_{o,n,\ell}(\varsigma) &=\alpha_{o,n}s_\ell(\varsigma-\tau_{o,n}) e^{j2\pi f_{o,n}\ell T_s},
\label{eq:object_echo}
\end{align}
where $\alpha_{u,n}=\sqrt{\beta_{u,n}}\,e^{j\varphi_{u,n}}$ and $\alpha_{o,n}=\sqrt{\beta_{o,n}}\,e^{j\varphi_{o,n}}$ are the complex echo gains of the target and object, respectively. The corresponding power gains $\beta_{u,n}$ and $\beta_{o,n}$ account for the \ac{RCS}, transmit beamforming gain, and bistatic free-space propagation loss. Their phases, delays, and Doppler frequencies are unknown. The echo models in~\eqref{eq:target_echo} and~\eqref{eq:object_echo}, as well as the replay model, assume a frequency-flat Doppler shift across the bandwidth and a constant delay over the $L$ symbols. These approximations hold when the Doppler frequency $f$ associated with the propagation motion satisfies $|f|B/f_c < 1/(LT_s)$, where $c$ is the speed of light and $f_c$ is the carrier frequency, such that the change in bistatic path length during the coherent processing interval is smaller than the range resolution $c/B$. In addition, $|f|\ll B/N$ ensures negligible Doppler-induced phase variation within an OFDM symbol. Their contributions to the \ac{DD} \ac{MF} outputs at receiver $n$ are
\begin{align}
\chi_{u,n}(\tau,f)
&=\alpha_{u,n}\mathcal{A}(\tau-\tau_{u,n},f-f_{u,n}), \label{eq:mf_e}\\
\chi_{o,n}(\tau,f)
&=\alpha_{o,n}\mathcal{A}(\tau-\tau_{o,n},f-f_{o,n}). \label{eq:mf_o}
\end{align}

\subsection{Spoofing Signal Model} \label{sec:spoof}
The replay signal at receiver $n$ for symbol $\ell$ is
\begin{equation}
y_{s,n,\ell}(\varsigma)= \alpha_{s,n} s_\ell(\varsigma-\tau_{s,n})e^{j2\pi f_{s,n}\ell T_s},
\end{equation}
where the replay delay $\tau_{s,n}$ and Doppler frequency $f_{s,n}$ are modeled as
\begin{equation}
\tau_{s,n} = \widetilde{\tau}_{s,n}+\tau_z,\quad 
f_{s,n} = \widetilde{f}_{s,n}+f_z,\quad n=1,\ldots,N_r, \label{eq:spoofing_doppler_model}
\end{equation}
with $\widetilde{\tau}_{s,n}$ and $\widetilde{f}_{s,n}$ denoting the physical propagation delay and Doppler frequency along the \ac{BS}--spoofer--receiver $n$ path, respectively. Here, $\tau_z$ and $f_z$ represent the additional delay and Doppler offsets introduced by the spoofer, where $\tau_z>0$ since the communication waveform $x_{\mathrm{c},\ell}(\varsigma)$ is unknown to the spoofer before transmission. The complex replay gain is $\alpha_{s,n}=\sqrt{\beta_{s,n}}\,e^{j\varphi_{s,n}}$, and $\beta_{s,n}$ accounts for the unknown retransmission gain of the spoofer and the free-space propagation loss along the BS–spoofer–receiver $n$ path. We assume $\tau_{s,n}\leq T_{\mathrm{CP}}$ for all $n$, so that the \ac{DD} \ac{MF} output corresponding to the replay is
\begin{align}
\chi_{s,n}(\tau,f)=\alpha_{s,n}\mathcal{A}(\tau-\tau_{s,n},f-f_{s,n}).
\label{eq:mf_s}
\end{align}

The passive spoofer reflection $\ybf_{p,n}(\varsigma)$ produces an \ac{MF} term with propagation delay and Doppler $(\widetilde{\tau}_{s,n}, \widetilde{f}_{s,n})$. We will assume that the spoofer has a negligible \ac{RCS} compared to the target and object, and thus is not detected in the \ac{MF} output. This can be considered as a worst-case assumption, since detection of the physical spoofer location can assist in detecting the presence of an attack.

\section{Problem Formulation} \label{sec:problem}
The objective is to determine whether the additional component in the observations beyond the target originates from an environmental object or a replay signal. The multistatic contributions of the target, environmental object, and replay signal are defined as
\begin{equation}
\ybf_q(\varsigma)=
\begingroup
\setlength{\arraycolsep}{2pt}
\begin{bmatrix}
\ybf^\top_{q,1}(\varsigma) & \ybf^\top_{q,2}(\varsigma) & \cdots & \ybf^\top_{q,N_r}(\varsigma)
\end{bmatrix}^{\top}
\endgroup,
\quad q\in\{u,o,s\}.
\label{eq:multistatic_vectors}
\end{equation}
The observations and noise components from all cooperating receivers are stacked into the joint observation and noise vectors, respectively, as
\begingroup
\setlength{\arraycolsep}{2pt}
\begin{align} \nonumber
\ybf(\varsigma)&=
\begin{bmatrix}\ybf_1^\top(\varsigma) & \ybf_2^\top(\varsigma) & \cdots & \ybf_{N_r}^\top(\varsigma) 
\end{bmatrix}^\top \in\mathbb{C}^{N_rL\times 1},\\
\zbf(\varsigma)&=
\begin{bmatrix}
\zbf_1^\top(\varsigma) & \zbf_2^\top(\varsigma) & \cdots & \zbf_{N_r}^\top(\varsigma)
\end{bmatrix}^\top \in\mathbb{C}^{N_rL\times 1}.
\label{eq:joint_observation}
\end{align}
\endgroup
Thus, the spoofing detection problem we consider can be formulated as the following binary hypothesis test:
\begin{align}
\mathcal{H}_0:\quad \ybf(\varsigma) &=\ybf_u(\varsigma)+\ybf_o(\varsigma)+\zbf(\varsigma), \label{eq:H0}\\
\mathcal{H}_1:\quad \ybf(\varsigma) &=\ybf_u(\varsigma)+\ybf_s(\varsigma)+\zbf(\varsigma),\label{eq:H1}
\end{align}
where $\mathcal{H}_0$ represents the presence of the target and object, while $\mathcal{H}_1$ represents the presence of the target and spoofer. Since the proposed detector considers only the two strongest received components, we focus on replays among these components and neglect any weaker object return under $\mathcal{H}_1$, as well as the passive spoofer reflection in \eqref{eq:received_signal}.

\subsection{Geometric Consistency with Perfect Measurements}\label{sec:consistency}
Each component produces a peak in \eqref{eq:mf} at its delay and Doppler frequency. Let $(\hat\tau_n, \hat f_n)$ denote the \ac{DD} pair of a component measured at receiver $n$. We first consider perfect delay and Doppler measurements to explain the detection principle without the effects of noise or estimation errors. The bistatic delay of a physical scatterer at ${\bf p}\in\mathbb{R}^3$ is
\begin{equation}
\tau_n({\bf p})=\frac{\|{\bf p}-{\bf p}_b\|+\|{\bf p}-{\bf p}_n\|}{c},
\label{eq:tau}
\end{equation}
where ${\bf p}_b$ and ${\bf p}_n$ denote the BS and receiver $n$ positions, respectively. The bistatic range is
\begin{equation}
R_n({\bf p})=c\tau_n({\bf p})
=\|{\bf p}-{\bf p}_b\|+\|{\bf p}-{\bf p}_n\|.
\label{eq:range}
\end{equation}
The Doppler frequency of a point scatterer at position ${\bf p}$ with velocity ${\bf v}$ is 
\begin{equation}
f_n({\bf p},{\bf v})=-\frac{1}{\lambda}\big({\bf u}_b({\bf p})+{\bf u}_n({\bf p})\big)^{\top}{\bf v},
\label{eq:doppler}
\end{equation}
where $\lambda=c/f_c$ is the wavelength. The unit vectors ${\bf u}_b({\bf p})$ and ${\bf u}_n({\bf p})$ from the \ac{BS} and receiver $n$ toward position ${\bf p}$, respectively, are defined as
\begin{equation}
{\bf u}_b({\bf p})=\frac{{\bf p}-{\bf p}_b}{\|{\bf p}-{\bf p}_b\|}, \qquad
{\bf u}_n({\bf p})=\frac{{\bf p}-{\bf p}_n}{\|{\bf p}-{\bf p}_n\|}.
\label{eq:u}
\end{equation}
For perfect \ac{DD} measurements, the pairs $(\hat{\tau}_n,\hat{f}_n)$ are geometrically
\emph{consistent} if a common position $\pbf$ and velocity $\vbf$ satisfy
\begin{equation}
\hat{\tau}_n=\tau_n(\pbf),\quad \hat{f}_n=f_n(\pbf,\vbf), \quad n=1,\ldots,N_r.
\label{eq:geometric_consistency}
\end{equation}
This condition assumes that the node positions are known accurately and that each component is a point scatterer observed at the same position by all receivers; errors in either increase the inconsistency under $\mathcal{H}_0$.

\subsection{Geometric Constraints on Spoofing}

The replay delays and Doppler frequencies in~\eqref{eq:spoofing_doppler_model} depend on the spoofer's position $\pbf_s$, velocity $\vbf_s$, and the artificial offsets ($\tau_z$, $f_z$) common to all receivers: 
\begin{equation}
\tau_{s,n}=\tau_n(\pbf_s)+\tau_z,\quad
f_{s,n}=f_n(\pbf_s,\vbf_s)+f_z.
\label{eq:spoof_geo}
\end{equation}
Thus, for a given position and velocity, the spoofer cannot independently control the delay, Doppler, or received gain at each receiver. In particular, the common offsets do not affect the inter-receiver \ac{DD} differences, which may reveal geometric \textit{inconsistencies} in the replay measurements.

Nevertheless, a spoofer with knowledge of the system geometry may choose its position and artificial offsets to mimic a false target at position $\pbf$ with velocity $\vbf$. For the replay to be geometrically consistent across all receivers, $\tau_{s,n}=\tau_n(\pbf)$ and $f_{s,n} = f_n(\pbf,\vbf)$ for all $n$; hence, the offsets must satisfy
\begin{equation}
\begin{aligned}
\tau_z &= \tau_n(\pbf)-\tau_n(\pbf_s),\\ f_z &= f_n(\pbf,\vbf)-f_n(\pbf_s,\vbf_s),
\end{aligned} \quad n=1,\ldots,N_r.
\label{eq:spoofer_offset_constraints}
\end{equation}
These conditions require the same delay and Doppler offsets to hold for every receiver. Moreover, the causality constraint $\tau_z>0$ requires the bistatic range of the false target to exceed that of the spoofer at every receiver, i.e., $R_n(\pbf)>R_n(\pbf_s)$ for all $n$. Therefore, the spoofer's ability to produce geometrically consistent measurements depends on its location relative to the cooperating receivers and the existence of feasible common offsets. Such configurations motivate the geometric ``blind zones'' discussed later in Section~\ref{sec:blind}.

\subsection{Unknown Peak Association}\label{sec:assoc}
Under both hypotheses, two signal components are present, but not every receiver may detect both \ac{DD} peaks, and the detected \ac{DD} pairs cannot be directly associated with their corresponding components across receivers.
Let $\mathcal{R}$ denote the set of receivers with two detected peaks. If both peaks are detected at every receiver, then $\mathcal{R}=\{1,\ldots,N_r\}$. To avoid duplicate associations caused by interchanging the component labels, the two peaks at the first receiver in $\mathcal{R}$ are assigned to components 1 and 2. At each remaining receiver, both possible assignments are considered, resulting in $2^{|\mathcal{R}|-1}$ candidate cross-receiver associations that form the set below
\begin{equation}
\mathcal{S}= \left\{a_1,\ldots,a_{2^{|\mathcal{R}|-1}}\right\}.
\label{eq:association_set}
\end{equation}
Let $(\hat{\tau}_{n,k},\hat{f}_{n,k})$, $k\in\{1,2\}$, denote the two \ac{DD} pairs detected at each receiver $n\in\mathcal{R}$. Each association $a\in\mathcal{S}$ is a mapping $a:\mathcal{R}\to\{1,2\}$ that assigns pair $a(n)$ to component 1 and pair $3-a(n)$ to component 2. As described above, $a(n_1)=1$ at the first receiver $n_1\in\mathcal{R}$.

The geometric consistency of each component is evaluated under every candidate association. The inconsistency score for component $i\in\{1,2\}$ under association $a\in\mathcal{S}$ is defined as
\begin{equation}
\begin{aligned}
\mathcal{C}_i^{(a)}(\pbf,\vbf) =\sum_{n\in\mathcal{R}}\Bigg[
&w_\tau \frac{\bigl(\hat\tau_{i,n}^{(a)}-\tau_n(\pbf)\bigr)^2}{\Delta_\tau^2}\\
+&w_f \frac{\bigl(\hat f_{i,n}^{(a)}-f_n(\pbf,\vbf)\bigr)^2}{\Delta_f^2}\Bigg],
\end{aligned}
\label{eq:inconsistency_cost}
\end{equation}
where $(\hat\tau^{(a)}_{i,n},\hat f^{(a)}_{i,n})$ is the \ac{DD} pair assigned to component $i$ at receiver $n$ under association $a$. The nominal delay and Doppler resolutions are $\Delta_\tau=1/B$ and $\Delta_f=1/(LT_s)$, respectively. The nonnegative weights satisfy $w_\tau+w_f=1$, so the score measures the sum of the weighted squared differences between the observed and predicted \ac{DD} values, normalized by the resolutions, across the receivers.

For given sets of admissible positions $\mathcal{P}\subset\mathbb{R}^3$ and velocities $\mathcal{V}=\{\vbf:\|\vbf\|\leq v_{\max}\}$, where $v_{\max}$ is the maximum speed of a physical object, the minimum inconsistency score for component $i$ under association $a$ is
\begin{equation}
\mathcal{C}_i^\star(a)=\min_{\pbf\in\mathcal{P},\,\vbf\in\mathcal{V}}
\mathcal{C}_i^{(a)}(\pbf,\vbf).
\label{eq:min_inconsistency}
\end{equation}
To evaluate the geometric consistency of both components while accounting for unknown peak associations, we define the detection statistic as
\begin{equation}
T=\min_{a\in\mathcal{S}}\max_{i\in\{1,2\}}
\mathcal{C}_i^\star(a).
\label{eq:detection_statistic}
\end{equation}
With perfect \ac{DD} measurements and $|\mathcal{R}|>n_p$, where $n_p$ is the dimension of the position coordinates, the statistic $T$ behaves as follows. Under $\mathcal{H}_0$, the correct association $a$ separates the target and object peaks, both of which satisfy~\eqref{eq:geometric_consistency} at their true positions and velocities, assumed to lie in $\mathcal{P}$ and $\mathcal{V}$. Hence, $\mathcal{C}_1^\star(a)=\mathcal{C}_2^\star(a)=0$ and $T=0$. Under $\mathcal{H}_1$, the target remains geometrically consistent under the correct association. In this case, $T=0$ if and only if either (i)~the replay satisfies~\eqref{eq:spoofer_offset_constraints} for some $\pbf\in\mathcal{P}$ and $\vbf\in\mathcal{V}$, or (ii)~an alternative candidate association makes both components geometrically consistent. Otherwise, $T>0$, indicating the presence of a replay attack.

\section{Proposed Detection Method} \label{sec:method}
The previous section established the detection principle assuming perfect delay and Doppler measurements. In practice, these measurements are estimated from noisy received signals, resulting in nonzero inconsistency scores, and a weak component may be missed at some receivers. To address these challenges, the proposed detector first estimates the \ac{DD} pairs at each receiver using matched filtering and \ac{CA-CFAR} detection, evaluates the position–velocity consistency of each component over the possible associations, and compares the resulting statistic with a threshold calibrated under $\mathcal{H}_0$ for a prescribed \ac{FA} probability.

\subsection{Delay--Doppler Peak Detection and Estimation} \label{sec:dd}
At each receiver, the \ac{FC} estimates the \ac{DD} pairs of up to two components through four steps: it computes the \ac{DD} map, estimates the local noise level and the detection threshold, detects the components successively, and refines their \ac{DD} pairs. The estimated \ac{DD} pairs are then used to evaluate the position--velocity consistency across receivers.

\steplabel{1}{Delay--Doppler map:} The \ac{FC} evaluates the \ac{MF} output in~\eqref{eq:mf} over an oversampled
\ac{DD} grid $\mathcal{T}\times\mathcal{F}$, with delay spacing $\Delta_\tau/O_\tau$ and Doppler spacing at most $\Delta_f/O_f$, where $O_\tau$ and $O_f$ are the respective oversampling factors, and $N_f = |\mathcal{F}|$ is the number of Doppler grid points. This provides $O_\tau$ and at least $O_f$ samples per resolution interval in the delay and Doppler dimensions, respectively, reducing the mismatch between the true \ac{DD} parameters and their nearest grid points~\cite{Rabaste2016}.
The \ac{DD} power is defined as
\begin{equation}
P_n(\tau,f)=|\chi_n(\tau,f)|^2,\quad
(\tau,f)\in\mathcal{T}\times\mathcal{F}.
\label{eq:dd_power}
\end{equation}

\steplabel{2}{Local noise estimation and threshold:} To detect signal components in the \ac{DD} map, the power at each grid point is compared with a threshold determined from the surrounding noise level. Assuming \ac{AWGN}, the \ac{MF} output in the absence of signal components follows
\begin{equation}
\chi_n(\tau,f)\sim
\mathcal{CN}(0,\sigma_{{\rm DD},n}^{2}),
\label{eq:dd_noise}
\end{equation}
where $\sigma_{{\rm DD},n}^{2}$ denotes the unknown post-\ac{MF} noise variance. Hence, the \ac{DD} power $P_n(\tau,f)$ follows an exponential distribution with mean $\sigma_{{\rm DD},n}^{2}$ in the absence of signal components. 

Since this variance is unknown, we use a \ac{CA-CFAR} detector~\cite{Xia2024DD, Richards2014,Paolo2025} to estimate the local noise power from the surrounding reference cells:
\begin{equation}
\hat{\sigma}_{{\rm DD},n}^{2}(\tau,f)=\frac{1}{|\mathcal{W}_n(\tau,f)|}
\sum_{\substack{(\tau',f')\in\\\mathcal{W}_n(\tau,f)}}P_n(\tau',f'),
\label{eq:dd_noise_est}
\end{equation}
 where $\mathcal{W}_n(\tau,f)$ contains the reference grid points within $N_W$ resolution cells of the \ac{CUT} $(\tau,f)$, excluding $N_G$ guard cells. We define $P_{\rm FA,DD}$ as the desired upper bound on the probability of at least one false detection in a noise-only map. Since the \ac{CA-CFAR} detector examines $|\mathcal{T}||\mathcal{F}|$ grid points, the \ac{FA} probability allocated to each grid point is
\begin{equation}
\bar P_{\rm FA} =\frac{P_{\rm FA,DD}}{|\mathcal{T}||\mathcal{F}|}. \label{eq:pfa_grid}
\end{equation}


To determine the \ac{CA-CFAR} threshold, we account for the correlation between neighboring grid points introduced by oversampling. Since these points cannot be treated as independent reference samples, we approximate their effective number by counting the nominal resolution cells within the reference window, excluding the guard region, as
\begin{equation}
N_c\approx (2N_W+1)^2-(2N_G+1)^2. \label{eq:Nc}
\end{equation}
Using this effective reference-cell count, the local \ac{CA-CFAR} threshold is computed as
\begin{equation}
\Gamma_{{\rm DD},n}(\tau,f) =\kappa\hat{\sigma}_{{\rm DD},n}^{2}(\tau,f), \label{eq:dd_cfar_threshold}
\end{equation}
where $\kappa=N_c\left[\bar P_{\rm FA}^{-1/N_c}-1\right]$ is the conventional \ac{CA-CFAR} scaling factor evaluated using the effective number of reference samples.

\steplabel{3}{Successive detection:} At each receiver, up to two components are detected sequentially using successive interference cancellation, as in the CLEAN algorithm~\cite{Tsao1988} and matching pursuit~\cite{Mallat1993}. Let $P_n^{(k)}$ denote the \ac{DD} power map at detection iteration $k\in\{1,2\}$, with $P_n^{(1)}=P_n$. The strongest peak is identified at $(\bar\tau_{n,k},\bar f_{n,k})$, and the peak is accepted as a detected component if
\begin{equation}
P_n^{(k)}(\bar\tau_{n,k},\bar f_{n,k}) > \Gamma_{\mathrm{DD},n}(\bar\tau_{n,k},\bar f_{n,k}). \label{eq:detect}
\end{equation}
Once a peak is detected, parabolic interpolation is used to estimate its delay and Doppler more accurately between the grid points~\cite{Gasior2004}, yielding $(\hat\tau_{n,k},\hat f_{n,k})$. After estimating and subtracting the detected component, another peak is found. To avoid detecting the same component again, grid points within $N_{\rm pk}$ nominal resolution cells of the previously detected peak are excluded in both delay and Doppler.

Using the estimated \ac{DD} parameters $(\hat\tau_{n,k},\hat f_{n,k})$, the waveform of the detected component is reconstructed as
\begin{equation}
q_{n,k,\ell}(\varsigma) =s_\ell(\varsigma-\hat\tau_{n,k}) e^{j2\pi\hat f_{n,k}\ell T_s}, \quad \ell=0,\ldots,L-1.
\label{eq:component_template}
\end{equation}
The corresponding complex amplitude is estimated by least squares as
\begin{equation}
\hat\alpha_{n,k} =\frac{{\bf q}^H_{n,k} {\bf y}_n^{(k)}}
{\left\|{\bf q}_{n,k}\right\|^2},
\label{eq:ls_gain}
\end{equation}
where ${\bf q}_{n,k}$ and ${\bf y}_n^{(k)}$ denote the vectorized signal and residual observation at detection step $k$, respectively, with ${\bf y}_n^{(1)}={\bf y}_n$. The estimated contribution of the detected component is then subtracted from the received signal:
\begin{equation}
y^{(k+1)}_{n,\ell}(\varsigma) =y^{(k)}_{n,\ell}(\varsigma)-\hat\alpha_{n,k}q_{n,k,\ell}(\varsigma), \label{eq:successive_cancel}
\end{equation}
where $y^{(1)}_{n,\ell}(\varsigma)=y_{n,\ell}(\varsigma)$. The resulting residual is used to construct the \ac{DD} power map $P_n^{(k+1)}$ for detecting the next component.

\steplabel{4}{Peak refinement:} When two received components have similar delays and Doppler frequencies, their overlapping sidelobes can affect the estimated peak locations. To mitigate this interference, we apply the RELAX algorithm~\cite{Li1996} to alternately update the delay and Doppler estimates of each component after subtracting the estimated contribution of the other. The signal templates of the two detected components are
collected in the matrix
${\bf Q}_n =\begin{bmatrix}{\bf q}_{n,1} & {\bf q}_{n,2}\end{bmatrix}$. 
The complex amplitudes are then jointly estimated from the original observation using least squares as
\begin{equation}
\hat{\boldsymbol{\alpha}}_n=\left({\bf Q}_n^{H}{\bf Q}_n\right)^{-1}{\bf Q}_n^{H}{\bf y}_n
=\begin{bmatrix}
\hat\alpha_{n,1}\\ \hat\alpha_{n,2}
\end{bmatrix}. \label{eq:joint_ls_gain}
\end{equation}
During each refinement cycle, the \ac{DD} pair $(\hat\tau_{n,k},\hat f_{n,k})$ is updated by searching for the strongest peak within $N_{\rm pk}$ nominal resolution cells of its current estimate in both delay and Doppler, followed by parabolic interpolation. The procedure alternates between the two components for two cycles.

\subsection{Position--Velocity Consistency-Based Detection} \label{sec:pv}
We next evaluate whether the associated \ac{DD} measurements can be explained by a common position and velocity across the cooperating receivers using the inconsistency score $\mathcal{C}_i^{(a)}(\pbf,\vbf)$ in~\eqref{eq:inconsistency_cost}. 
The position and velocity are restricted to the feasible sets $\mathcal{P}$ and $\mathcal{V}$ in~\eqref{eq:min_inconsistency}, respectively.
At a given position $\pbf$, the Doppler model in~\eqref{eq:doppler} is linear in velocity. The constrained least-squares estimate is therefore
\begin{equation}
\hat{\vbf}^{(a)}_i(\pbf) =\arg\min_{\vbf\in\mathcal{V}}\left\|
\Abf(\pbf)\vbf-\hat{\fbf}^{(a)}_i\right\|^2, \label{eq:vhat}
\end{equation}
where $\Abf(\pbf)$ has rows $-\gbf_n^\top(\pbf)/\lambda$, with $\gbf_n(\pbf)\triangleq \ubf_b(\pbf)+\ubf_n(\pbf)$, and $\hat{\fbf}^{(a)}_i$ collects the associated Doppler estimates for $n\in\mathcal{R}$. If the unconstrained estimate ${\bf A}^{\dagger}({\bf p})\hat{\bf f}^{(a)}_i$ satisfies the velocity bound $\|{\bf A}^{\dagger}({\bf p})\hat{\bf f}^{(a)}_i\|
\leq v_{\max}$, it remains optimal. Otherwise, the constrained estimate lies on the boundary of $\mathcal{V}$ and equals $\hat{\vbf}^{(a)}_i(\pbf)=\big({\bf A}^{\top}({\bf p}){\bf A}({\bf p})+\mu{\bf I}\big)^{-1}{\bf A}^{\top}({\bf p})\hat{\bf f}^{(a)}_i$, where $\mu>0$ is chosen such that $\|\hat{\vbf}^{(a)}_i(\pbf)\|=v_{\max}$. Substituting~\eqref{eq:vhat} into the inconsistency score in~\eqref{eq:inconsistency_cost} reduces the optimization to a position search:
\begin{align}
\hat{\pbf}^{(a)}_i &=\arg\min_{\pbf\in\mathcal{P}}
\mathcal{C}^{(a)}_i \big(\pbf,\hat{\vbf}^{(a)}_i(\pbf)\big),
\nonumber\\ 
\mathcal{C}^\star_i(a) &=\mathcal{C}^{(a)}_i \big(\hat{\pbf}^{(a)}_i,
\hat{\vbf}^{(a)}_i(\hat{\pbf}^{(a)}_i)\big). \label{eq:fit}
\end{align}
The position search uses the Nelder--Mead method, initialized at the grid point in $\mathcal{P}$
that minimizes the mismatch between predicted and measured delays.

\subsection{Identifiability and Search Region} \label{sec:identifiability}

The consistency test requires sufficient independent \ac{DD} measurements to distinguish physically consistent targets from replay signals. Let $n_p$ denote the dimension of the position coordinates ({i.e.}, $n_p=2$ or $n_p=3$). The position and velocity then comprise $2n_p$ unknown parameters. Each receiver provides one delay and one Doppler measurement per component, giving $2N_r$ measurements when both components are detected at every receiver. The $2|\mathcal{R}|$ measurements are therefore redundant only if $|\mathcal{R}| > n_p$. When $n_p=3$, at least four receivers must detect both components, assuming sufficient geometric diversity. If $|\mathcal{R}|\le n_p$, too few receivers detect both components, so the measurements lack the redundancy required for the consistency test, and the \ac{FC} therefore does not have sufficient information to decide between $\mathcal{H}_0$ and $\mathcal{H}_1$. Under $\mathcal{H}_1$, this is counted as a missed detection, because a spoofing attack is present but remains undetected. Under $\mathcal{H}_0$, it is counted as neither a false alarm nor a correct decision, because the \ac{FC} makes no decision. However, such trials are still included in the total number of trials used to estimate both $P_D$ and $P_{\mathrm{FA}}$. The condition $|\mathcal{R}|>n_p$ is therefore necessary for the consistency test but does not guarantee replay detection, which also depends on the conditioning of the receiver geometry, as analyzed in Section~\ref{sec:blind}.

\begin{figure}[t]
    \centering
    \includegraphics[width=0.8\linewidth]{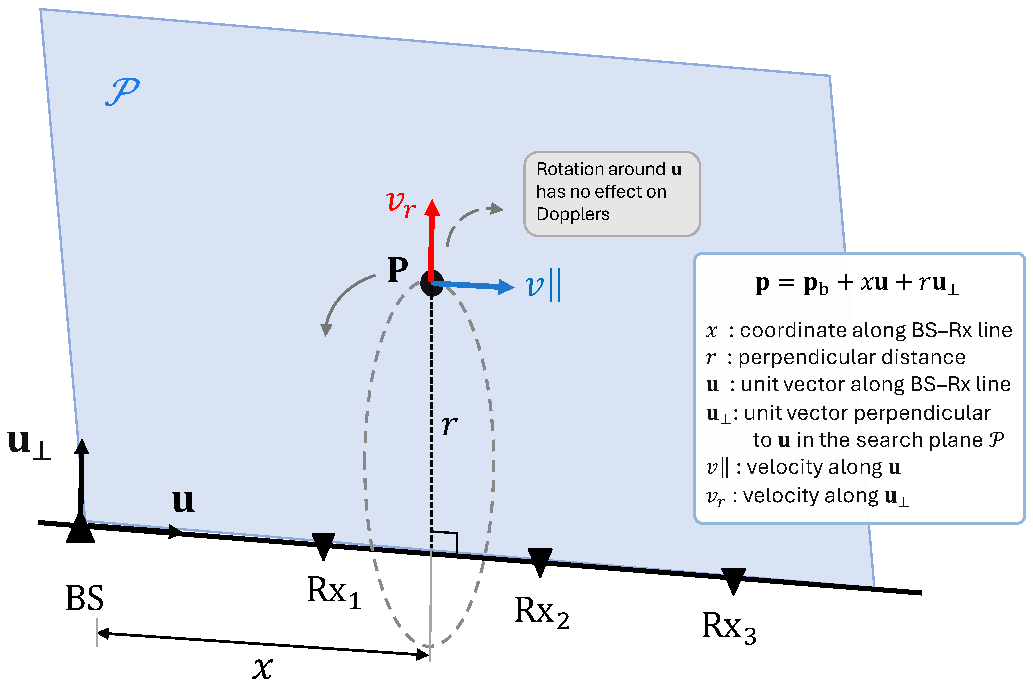}
    \caption{Collinear geometry showing the search half-plane $\mathcal{P}$, the position coordinates $(x,r)$, and the observable velocity components $(v_\parallel,v_r)$.}
    \label{fig:Geometry}
\end{figure}

In a collinear geometry, as illustrated in Fig.~\ref{fig:Geometry}, the \ac{BS} and receivers lie along a common direction $\ubf$. The delays depend only on the position coordinate $x$ along this line and the perpendicular distance $r$, while the Doppler frequencies depend only on the velocity components $v_\parallel$ and $v_r$ along $\ubf$ and $\ubf_\perp$, respectively, where $\ubf_\perp$ is the unit vector perpendicular to $\ubf$ pointing toward the scatterer; the remaining velocity component, corresponding to rotation about the common line, does not affect the Doppler frequencies. Each component is therefore characterized by four observable parameters, $(x,r,v_\parallel,v_r)$.
With three receivers, six \ac{DD} measurements are available to estimate these four parameters, providing two redundant measurements for the consistency test. Since the \ac{BS} and all receivers lie on one line, this geometry has the least angular diversity, which makes it a conservative choice for evaluating the detector. Due to the rotational symmetry of the collinear geometry, the search region can be restricted to the half-plane
\begin{align}
\mathcal{P}=\bigl\{\pbf_b+x\ubf+r\ubf_\perp:\;
& x_{\min}\leq x\leq x_{\max},\ 0\leq r\leq r_{\max}\bigr\}.
\label{eq:search_region}
\end{align}
The limits $x_{\min}$ and $x_{\max}$ correspond to the smallest and largest node coordinates along the common line, while $r_{\max}$ is set to the longest \ac{BS}--receiver baseline, as illustrated in Fig.~\ref{fig:Geometry}.

\subsection{Decision Rule and Threshold Calibration}
\label{sec:stat}
Under $\mathcal{H}_0$, both received components are expected to satisfy the position--velocity consistency conditions for all receivers. When $|\mathcal{R}|>n_p$, the detection statistic $T$ in~\eqref{eq:detection_statistic} is computed from the estimated \ac{DD} pairs over all candidate cross-receiver associations. The decision rule is
\begin{equation}
\hat{\mathcal{H}} =\begin{cases}
\mathcal{H}_0, & T\le\eta,\\ \mathcal{H}_1, & T>\eta,
\end{cases} \label{eq:decision}
\end{equation}
where $\eta$ is the detection threshold. Since the distribution of $T$ depends on \ac{DD} estimation errors, cross-receiver association, and nonlinear position--velocity fitting, an analytical threshold is difficult to obtain. We therefore calibrate $\eta$ under $\mathcal{H}_0$ using Monte Carlo simulations for a prescribed \ac{FA} probability $\alpha_{\rm FA}$.

For the given \ac{BS} and receiver geometry, $N_{\rm cal}$ attack-free realizations are generated, each containing the target and one physical object with the same \ac{RCS}. The object position and velocity are drawn uniformly over $\mathcal{P}$ and $\mathcal{V}$, respectively, with independent noise generated for each realization. Among these realizations, only the $\tilde{N}_{\rm cal}$ satisfying $|\mathcal{R}|>n_p$ are used for calibration. Let $T^{(b)}$, $b=1,\ldots,\tilde N_{\rm cal}$, denote the resulting statistics. The threshold is determined from their empirical distribution as
\begin{equation}
\eta=\widehat{Q}_{1-\alpha_{\rm FA}} \left(\{T^{(b)}\}_{b=1}^{\tilde N_{\rm cal}}\right), \label{eq:eta}
\end{equation}
where $\widehat{Q}_{1-\alpha_{\rm FA}}(\cdot)$ denotes the empirical $(1-\alpha_{\rm FA})$-quantile. This threshold approximates the prescribed \ac{FA} probability conditioned on sufficient component detections.

\section{First-Order Analysis of Geometric Blind Zones} \label{sec:blind}
Although measurements from multiple receivers provide redundancy for testing geometric consistency, they do not guarantee the detection of every replay. Depending on receiver geometry, the artificial \ac{DD} offsets may be partially or completely explained by another position and velocity. The remaining mismatch may then fall below the detection threshold, giving rise to geometric blind zones. These blind zones depend on the receiver placement, spoofer position and velocity, replay offsets, admissible position--velocity region, and detection threshold.

While the nonlinear optimization in~\eqref{eq:fit} allows numerical evaluation of these blind zones, it does not directly reveal how replay offsets and receiver geometry affect the resulting inconsistency and apparent target displacement. We therefore employ a first-order Taylor approximation to obtain tractable analytical expressions for these relationships. To characterize these blind zones, we address the following two issues:
\begin{itemize}
    \item We determine the apparent target position and velocity that best explain the replay measurements across the receivers and quantify the minimum geometric inconsistency for given replay offsets in \textit{Proposition~\ref{prop:min_inc}.}
    \item We find which combinations of artificial offsets produce the largest displacement between the spoofer and the fitted apparent target while keeping the minimum inconsistency below the detection threshold in \textit{Proposition~\ref{prop:dmax}.}
\end{itemize}

To determine whether the replay measurements in~\eqref{eq:spoof_geo} can be explained by a physical target, consider an apparent target with position $\pbf_s+\dbf$ and velocity $\vbf_s+\ebf$, where $\dbf$ and $\ebf$ denote its position and velocity differences relative to the spoofer, respectively. Assuming small $\dbf$ and $\ebf$, the delay and Doppler frequency of the apparent target are approximated by first-order Taylor expansions around $(\pbf_s,\vbf_s)$ as
\begin{align}
\tau_n(\pbf_s+\dbf)
&\approx \tau_n(\pbf_s)
+\left.\frac{\partial\tau_n}{\partial\pbf}\right|_{\pbf=\pbf_s}^{\top}\dbf
\nonumber\\
&=\tau_n(\pbf_s)+\frac{\gbf_n^\top\dbf}{c},
\label{eq:local_delay}\\
f_n(\pbf_s+\dbf,\vbf_s+\ebf)
&\approx f_n(\pbf_s,\vbf_s)\nonumber\\
&\quad+\left.\frac{\partial f_n}{\partial\pbf}\right|_{(\pbf_s,\vbf_s)}^{\top}\dbf
+\left.\frac{\partial f_n}{\partial\vbf}\right|_{(\pbf_s,\vbf_s)}^{\top}\ebf
\nonumber\\
&=f_n(\pbf_s,\vbf_s)
-\frac{\dbf^\top{\bf H}_n\vbf_s+\gbf_n^\top\ebf}{\lambda},
\label{eq:local_doppler}
\end{align}
where $\gbf_n$ and ${\bf H}_n$ denote the gradient and Hessian of the bistatic range $R_n(\pbf)$ in~\eqref{eq:range}, evaluated at $\pbf_s$. Their expressions are given in Appendix~\ref{app:prop1}. The delay and Doppler residuals between the replay measurements and the apparent target are $r_{\tau,n}\triangleq \tau_{s,n}-\tau_n(\pbf_s+\dbf)$ and $r_{f,n}\triangleq f_{s,n}-f_n(\pbf_s+\dbf,\vbf_s+\ebf)$, respectively. Subtracting the first-order approximations in~\eqref{eq:local_delay} and~\eqref{eq:local_doppler} from the corresponding replay measurements in~\eqref{eq:spoof_geo}, we obtain
\begin{align}
r_{\tau,n}
&=\tau_z-\frac{\gbf_n^\top\dbf}{c},
\label{eq:local_delay_residual}\\
r_{f,n}
&=f_z+\frac{\dbf^\top{\bf H}_n\vbf_s+\gbf_n^\top\ebf}{\lambda}.
\label{eq:local_doppler_residual}
\end{align}
To formulate these residuals jointly for the receivers, we define
\begin{equation}
{\bf G}=
\begin{bmatrix}
{\bf g}_1^\top\\
\vdots\\
{\bf g}_{N_r}^\top
\end{bmatrix},
\quad{\bf M}=
\begin{bmatrix}
({\bf H}_1{\bf v}_s)^\top\\\vdots\\
({\bf H}_{N_r}{\bf v}_s)^\top
\end{bmatrix}.
\label{eq:local_matrices}
\end{equation}
The matrix ${\bf G}$ characterizes the sensitivity of delay to position and Doppler to velocity, while ${\bf M}$ captures the sensitivity of Doppler to position through the spoofer's motion.
Stacking \eqref{eq:local_delay_residual} and \eqref{eq:local_doppler_residual} over all receivers gives the delay and Doppler residual vectors as 
\begin{align}
{\bf r}_\tau&=\tau_z{\bf 1}-\frac{{\bf G}{\bf d}}{c},
\label{eq:local_delay_vector}\\
{\bf r}_f&=f_z{\bf 1}+\frac{{\bf M}{\bf d}+{\bf G}{\bf e}}{\lambda},
\label{eq:local_doppler_vector}
\end{align}
where ${\bf 1}$ is the $N_r \times 1$ all-ones vector. Substituting \eqref{eq:local_delay_vector} and \eqref{eq:local_doppler_vector} into~\eqref{eq:inconsistency_cost}, the first-order inconsistency score becomes
\begin{align}
\mathcal C({\bf d},{\bf e})
=
\frac{w_\tau}{\Delta_\tau^2}
\left\|\tau_z{\bf 1}-\frac{{\bf G}{\bf d}}{c}\right\|^2
+\frac{w_f}{\Delta_f^2}
\left\|f_z{\bf 1}+\frac{{\bf M}{\bf d}+{\bf G}{\bf e}}{\lambda}\right\|^2.
\label{eq:local_cost}
\end{align}
The minimum first-order geometric inconsistency of the replay, denoted by $\mathcal C_s^\star$, is obtained from
\begin{equation}
\mathcal{C}_s^\star =\min_{\substack{\pbf_s+\dbf\in\mathcal{P}\\
\vbf_s+\ebf\in\mathcal{V}}}\mathcal{C}(\dbf,\ebf).
\label{eq:local_min_cost}
\end{equation}
Since $\ebf$ appears only in the Doppler residual, the minimization can be performed sequentially. Given $\dbf$, the minimum-norm least-squares solution ${\bf e}^\star(\dbf)$ for the velocity correction without the constraint ${\bf v}_s+\ebf\in\mathcal{V}$ and the corresponding Doppler residual are derived in Appendix~\ref{app:prop1}. When the fitted velocity ${\bf v}_s+{\bf e}^\star$ lies in $\mathcal{V}$, substituting these expressions into~\eqref{eq:local_cost} reduces the minimization of the inconsistency score to an optimization over $\dbf$:
\begin{align}
\mathcal C_s^\star=\min_{{\bf p}_s+{\bf d}\in\mathcal{P}}\Bigg[&\frac{w_\tau}{\Delta_\tau^2}
\left\|\tau_z{\bf 1}-\frac{{\bf G}{\bf d}}{c}\right\|^2 \nonumber\\
&+\frac{w_f}{\Delta_f^2} \left\|{\bf P}_\perp
\left(f_z{\bf 1}+\frac{{\bf M}{\bf d}}{\lambda}\right) \right\|^2 \Bigg],
\label{eq:reduced_local_cost}
\end{align}
where ${\bf P}_\perp={\bf I}-{\bf G}{\bf G}^\dagger$. The resulting cost measures the delay and Doppler mismatch that cannot be eliminated through velocity adjustment. For a moving spoofer, ${\bf M}$ couples the position displacement to the remaining Doppler mismatch. For compactness, we rewrite~\eqref{eq:reduced_local_cost} as a least-squares problem
\begin{equation}
\mathcal C_s^\star=\min_{{\bf p}_s+{\bf d}\in\mathcal{P}}\left\|{\bf U}{\boldsymbol{\zeta}}-{\bf L}{\bf d}\right\|^2,
\label{eq:local_compact_cost}
\end{equation}
where
\begin{gather}
{\boldsymbol{\zeta}}=
\begin{bmatrix}
\tau_z/\Delta_\tau & f_z/\Delta_f
\end{bmatrix}^{\top}, \label{eq:local_offset}\\
\begin{aligned}
{\bf L}
&=\begin{bmatrix}
\displaystyle\frac{\sqrt{w_\tau}}{c\Delta_\tau}{\bf G}\\[2mm]
\displaystyle\frac{\sqrt{w_f}}{\lambda\Delta_f}{\bf P}_\perp{\bf M}
\end{bmatrix}, \quad
{\bf U}=\begin{bmatrix}
\sqrt{w_\tau}{\bf 1}&{\bf 0}\\{\bf 0}&-\sqrt{w_f}{\bf P}_\perp{\bf 1}
\end{bmatrix}.
\end{aligned}
\label{eq:local_LU}
\end{gather}

\begin{proposition}\label{prop:min_inc}
Under a first-order Taylor approximation around $({\bf p}_s,{\bf v}_s)$, let ${\bf d}^\star$ denote the minimizer in~\eqref{eq:local_compact_cost}, so that the fitted apparent target is ${\bf p}_s+{\bf d}^\star$. If ${\bf p}_s+{\bf L}^\dagger{\bf U}{\boldsymbol{\zeta}}\in\mathcal{P}$ and $\vbf_s+\ebf^\star(\mathbf{L}^\dagger\mathbf{U}\boldsymbol{\zeta})\in\mathcal{V}$, the minimum inconsistency score of the replay in~\eqref{eq:local_min_cost} is
\begin{equation}
\mathcal C_s^\star ={\boldsymbol{\zeta}}^\top{\bf K}{\boldsymbol{\zeta}},
\label{eq:local_quadratic_cost}
\end{equation}
where
\begin{equation}
{\bf K}={\bf U}^\top
({\bf I}-{\bf L}{\bf L}^\dagger){\bf U}\succeq{\bf 0},\label{eq:local_K}
\end{equation}
and the fitted apparent target is displaced from the spoofer by the minimum-norm least-squares solution
\begin{equation}
{\bf d}^\star={\bf L}^\dagger{\bf U}{\boldsymbol{\zeta}}.\label{eq:local_optimal_displacement}
\end{equation}
Otherwise, $\mathcal C_s^\star$ in~\eqref{eq:local_compact_cost} is at least ${\boldsymbol{\zeta}}^\top{\bf K}{\boldsymbol{\zeta}}$.
\end{proposition}

\begin{proof}
See Appendix~\ref{app:prop1}.
\end{proof}

The matrix ${\bf K}$ quantifies the remaining mismatch between the replay measurements and those predicted by the best-fitting position and velocity. Under the first-order Taylor approximation, the replay is predicted to pass the geometric consistency test when $\mathcal C_s^\star\leq\eta$, which, by Proposition~\ref{prop:min_inc}, requires
\begin{equation}
\zetabf^\top{\bf K} \zetabf \leq\eta.
\label{eq:local_undetected_condition}
\end{equation}
This inequality, referred to as the first-order consistency condition, identifies the combinations of artificial delay and Doppler offsets for which the replay may remain undetected. We next consider how far away the fitted apparent target at ${\bf p}_s+{\bf d}^\star$ can lie from the spoofer when the replay passes the test $\mathcal C_s^\star\leq\eta$.

\begin{proposition}\label{prop:dmax}
Let ${\bf D}={\bf L}^\dagger{\bf U}$ and assume ${\bf K}\succ{\bf 0}$. Consider the largest first-order displacement of an undetected replay
\begin{equation}
d_{\max}({\bf p}_s,{\bf v}_s)=\max_{\substack{
\mathcal C_s^\star({\boldsymbol{\zeta}})\leq\eta\\ \zeta_1\geq0}} \|{\bf d}^\star({\boldsymbol{\zeta}})\|, \label{eq:local_dmax}
\end{equation}
where $\mathcal C_s^\star({\boldsymbol{\zeta}})$ and ${\bf d}^\star({\boldsymbol{\zeta}})$ are the minimum and the minimizer of~\eqref{eq:local_compact_cost}, and the constraint $\zeta_1=\tau_z/\Delta_\tau\geq0$ follows from $\tau_z>0$. If $\pbf_s+\mathbf{D}\boldsymbol{\zeta}\in\mathcal{P}$ and $\vbf_s+\ebf^\star(\mathbf{D}\boldsymbol{\zeta}) \in\mathcal{V}$ for all ${\boldsymbol{\zeta}}$ that satisfy~\eqref{eq:local_undetected_condition} and $\zeta_1\geq0$, then 
\begin{equation}
d_{\max}({\bf p}_s,{\bf v}_s) =\sqrt{\eta\,\lambda_{\max}\left(
{\bf K}^{-1/2}{\bf D}^\top{\bf D}{\bf K}^{-1/2} \right)}. \label{eq:local_dmax_eig}
\end{equation}
This value is attained at the normalized offsets
\begin{equation}
{\boldsymbol{\zeta}}^\star=\sqrt{\eta}\,{\bf K}^{-1/2}{\bf y}_{\max}, \label{eq:local_optimal_z}
\end{equation}
where ${\bf y}_{\max}$ is a unit-norm eigenvector corresponding to the largest eigenvalue in~\eqref{eq:local_dmax_eig}, whose sign is chosen such that $\zeta_1^\star\geq0$, i.e., at the replay offsets
\begin{equation}
\tau_z^\star=\Delta_\tau \zeta_1^\star, \qquad
f_z^\star=\Delta_f \zeta_2^\star. \label{eq:local_optimal_offsets}
\end{equation}
\end{proposition}
\begin{proof}
See Appendix~\ref{app:prop2}.
\end{proof}

\section{Simulation Results} \label{sec:results}

The simulation parameters are summarized in Table~\ref{tab:params}.  
The \ac{BS} and receivers are positioned along the $x$-axis in a collinear geometry with $n_p=2$, so that $|\mathcal{R}|\geq 3$ is required. The target, object, and spoofer are located at distances of $150$, $100$, and $120$~m from the \ac{BS} with perpendicular distances $r=\sqrt{y^2+z^2}$ of $30$, $20$, and $10$~m from the collinear axis, respectively.
The post-\ac{MF} target \ac{SNR} at receiver $n$ is defined as
\begin{equation}
\gamma_n =\frac{|\chi_{u,n}(\tau_{u,n},f_{u,n})|^2} {\sigma^2_{{\rm DD},n}},
\label{eq:snr}
\end{equation}
where $\chi_{u,n}$ is the noise-free target contribution in~\eqref{eq:mf_e}, and $\sigma^2_{{\rm DD},n}$ is the post-\ac{MF} noise variance in~\eqref{eq:dd_noise}. 
The detector performance is evaluated in terms of the detection probability $P_D=\Pr(\hat{\mathcal{H}}=\mathcal{H}_1\mid\mathcal{H}_1)$
and the \ac{FA} probability $P_{\mathrm{FA}}=\Pr(\hat{\mathcal{H}}=\mathcal{H}_1 \mid\mathcal{H}_0)$. Both probabilities are estimated using Monte Carlo simulations with $N_{\rm MC}$ independent realizations per hypothesis at each operating point, including those with $|\mathcal{R}|\leq n_p$, which are counted as missed detections under $\mathcal{H}_1$.

\begin{figure}[t]
    \centering
    \includegraphics[width=0.87\linewidth]{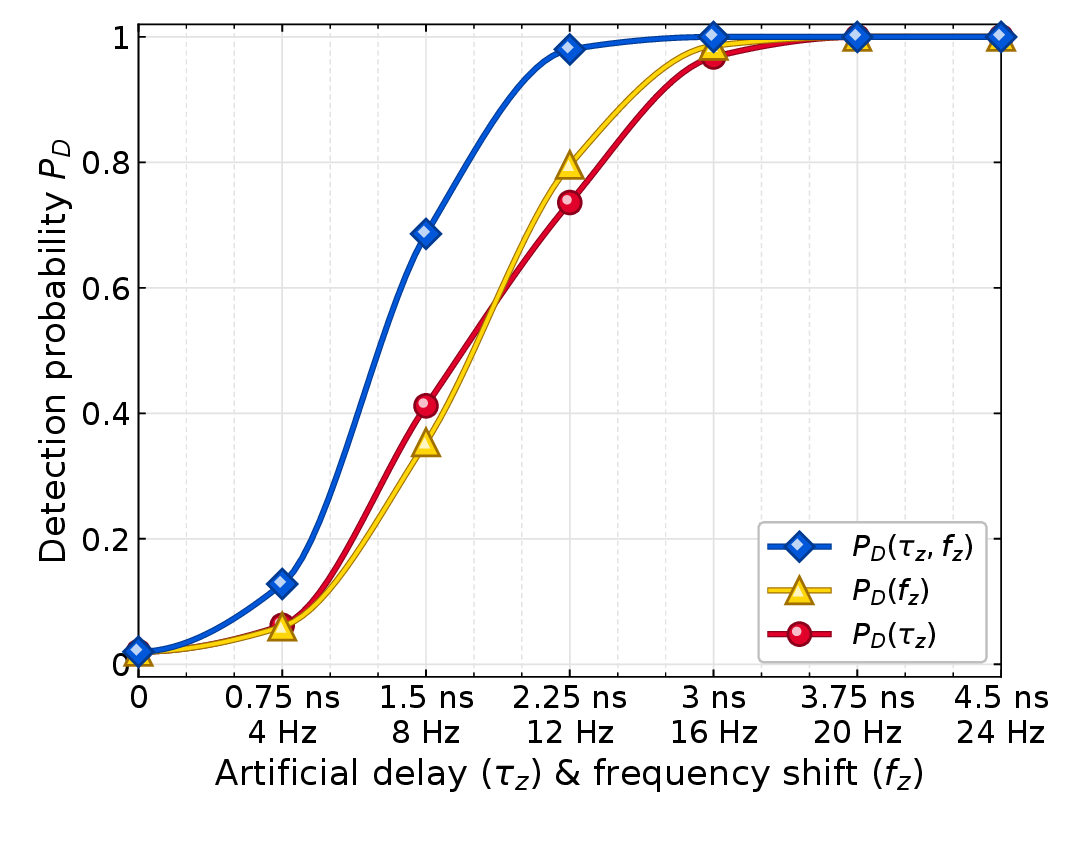}
    \caption{\centering $P_D$ vs. artificial spoofing offsets for $N_r=3$ at $\gamma_1=39$~dB.}
    \label{fig:offsets}
\end{figure}

Fig.~\ref{fig:offsets} shows the detection probability $P_D$ as a function of artificial delay and frequency shifts at $\gamma_1=39$~dB. The three curves correspond to joint delay--frequency offsets $(\tau_z,f_z)$, frequency-only $(0,f_z)$, and delay-only $(\tau_z, 0)$. As the offsets increase, the resulting \ac{DD} measurements become less consistent with a common physical position and velocity across the receivers, and $P_D$ increases. At $\tau_z=2.25$~ns and $f_z=12$~Hz, the joint offsets give $P_D=0.98$ compared to $0.80$ and $0.74$ when only a Doppler or delay offset is applied, respectively. At $\tau_z=3$~ns and $f_z=16$~Hz, $P_D$ exceeds $0.96$ for all three cases. However, the required offset depends on the spoofer position and is larger in blind zones.

\begin{figure}[t]
    \centering
    \includegraphics[width=0.87\linewidth]{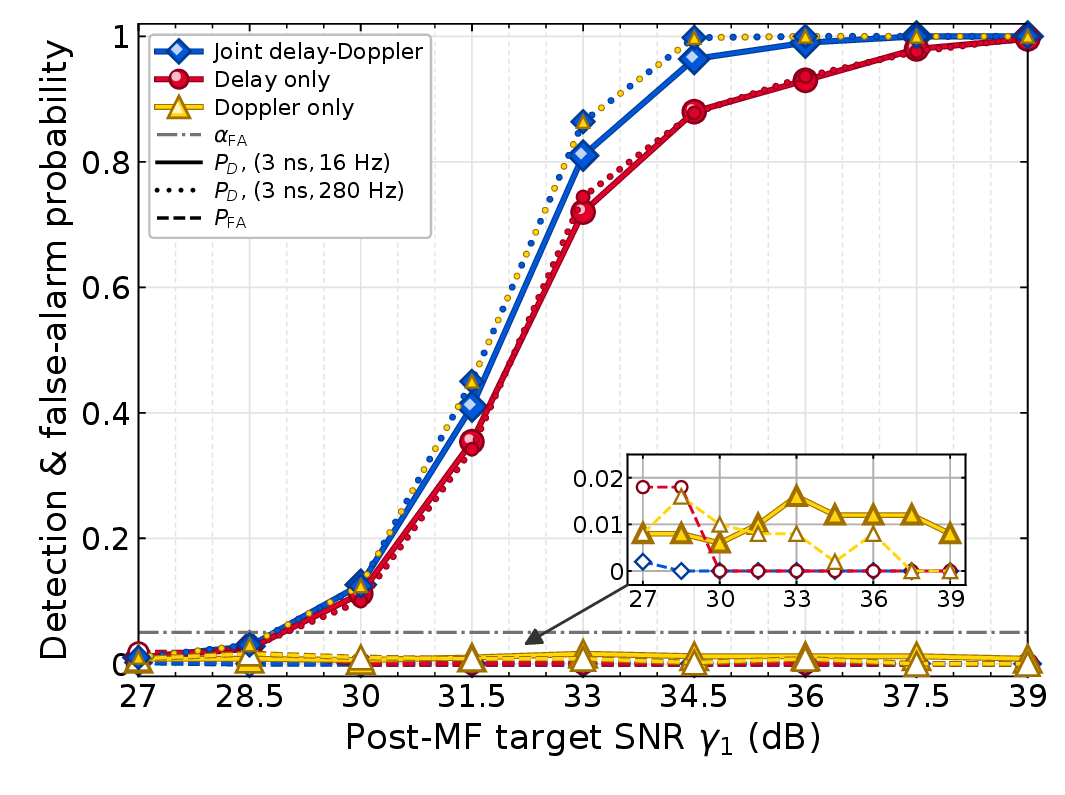}
    \caption{\centering $P_D$ and $P_\text{FA}$ vs. $\gamma_1$ for joint \ac{DD}, delay-only, and Doppler-only inconsistency scores for the replay attack $(\tau_z,f_z)=(3~\mathrm{ns},16~\mathrm{Hz})$ (solid), and $P_D$ for $(\tau_z,f_z)=(3~\mathrm{ns},280~\mathrm{Hz})$ (dotted).}
    \label{fig:baseline}
\end{figure}

\begin{table}[t]
\caption{Simulation Parameters}
\label{tab:params}
\centering
\footnotesize
\setlength{\tabcolsep}{2.5pt}
\renewcommand{\arraystretch}{0.95}
\resizebox{\columnwidth}{!}{%
\begin{tabular}{@{}lr@{\hspace{4pt}\vrule\hspace{4pt}}lr@{}}
\toprule
\textbf{Parameter (Symbol)} & \textbf{Value} &
\textbf{Parameter (Symbol)} & \textbf{Value} \\
\midrule
\multicolumn{2}{@{}l@{\hspace{4pt}\vrule\hspace{4pt}}}{\textit{System Parameters}} &
\multicolumn{2}{l@{}}{\textit{Geometry and Motion}} \\
\midrule
Carrier frequency $f_c$ & $6$~GHz & BS position ${\bf p}_b$ & $[0,0,0]^{\top}$~m \\
Wavelength $\lambda$ & $0.05$~m & Rx$_1$ position ${\bf p}_1$ & $[100,0,0]^{\top}$~m \\
Number of receivers $N_r$ & $3$ & Rx$_2$ position ${\bf p}_2$ & $[200,0,0]^{\top}$~m \\
Signal bandwidth $B$ & $200$~MHz & Rx$_3$ position ${\bf p}_3$ & $[300,0,0]^{\top}$~m \\
Number of subcarriers $N$ & $1024$ & Target position ${\bf p}_u$ & $[146.97,18,24]^{\top}$~m \\
Useful symbol duration $T_u$ & $5.12$~$\mu$s & Object position ${\bf p}_o$ & $[97.98,12,16]^{\top}$~m  \\
Cyclic prefix $T_{\mathrm{CP}}$ & $3$~$\mu$s & Spoofer position ${\bf p}_s$ & $[119.58,6,8]^{\top}$~m\\
Symbol duration $T_s$ & $8.12$~$\mu$s & Target velocity ${\bf v}_u$ & $[15,0,0]^{\top}$~m/s\\
Number of symbols $L$ & $4618$ &  Object velocity ${\bf v}_o$ & $[8,0,0]^{\top}$~m/s  \\
Delay resolution $\Delta_\tau$ & $5$~ns & Spoofer velocity ${\bf v}_s$ & $[5,0,0]^{\top}$~m/s \\
Doppler resolution $\Delta_f$ & $26.7$~Hz & Search region $\mathcal P$ & $0\leq x,r\leq300$~m \\
\midrule
\multicolumn{4}{@{}l@{}}{\textit{Spoofing and Detector Parameters}} \\
\midrule
Replay delay $\tau_z$ & $3/50$~ns & DD-map false-peak prob. $P_{\mathrm{FA,DD}}$ & $0.01$ \\
Frequency shift $f_z$ & $16/50$~Hz & Consistency weights $w_\tau/w_f$ & $0.5/0.5$ \\
CFAR half-widths $N_G/N_W$ & $2/16$ & Calibration trials $N_{\rm cal}$ & $2000$ \\
Doppler grid points $N_f$ & $32768$ & Calibration max. speed $v_{\max}$ & $15$~m/s \\
Oversampling factors $O_\tau/O_f$ & $2/4$ & Peak neighborhood $N_{\rm pk}$ & $1.5$ cells \\
Test FA probability $\alpha_{\mathrm{FA}}$ & $0.05$ & Monte Carlo trials $N_{\rm MC}$ & $500$ \\
\bottomrule
\end{tabular}
}
\end{table}

Fig.~\ref{fig:baseline} compares the detection probability $P_D$ and false-alarm probability $P_{\mathrm{FA}}$ as functions of the \ac{SNR} for three detection cases: joint \ac{DD}, delay-only, and Doppler-only detection. All three cases consider the same replay attack with $(\tau_z,f_z)=(3~\mathrm{ns},16~\mathrm{Hz})$ (solid lines) and 
$(\tau_z,f_z)=(3~\mathrm{ns},280~\mathrm{Hz})$ (dotted lines), but differ in the information used by the \ac{FC} to evaluate the inconsistency score in~\eqref{eq:inconsistency_cost}. The joint detector achieves the highest $P_D$, reaching $0.81$ at $33$~dB compared with $0.72$ for the delay-only detector. At low \ac{SNR}, the difference is smaller because the replay is often detected by fewer than three receivers, so the consistency test cannot be performed. As discussed in Section~\ref{sec:identifiability}, the delay-only detector uses three delay measurements to fit the two position variables $(x,r)$, leaving one additional constraint to reveal $\tau_z$. The Doppler-only detector uses three Doppler measurements to fit four variables, $(x,r,v_\parallel,v_r)$, and therefore has enough freedom to closely match the observations even in the presence of $f_z$. In contrast, the joint detector uses six \ac{DD} measurements to fit the same four variables, leaving two additional constraints, which makes the replay mismatch more evident. The Doppler-only detector achieves only $P_D\leq0.02$, close to its $P_{\mathrm{FA}}$, as it fits the observations almost exactly under both hypotheses. For $(\tau_z,f_z)=(3~\mathrm{ns},280~\mathrm{Hz})$ (dotted), however, fitting the three Doppler measurements requires a speed above $v_{\max}=15$~m/s. The Doppler-only detector therefore detects the replay whenever at least three receivers detect both components, achieving the same detection performance as the joint detector. At $f_z\leq260$~Hz, the $P_D$ of the Doppler-only detector remains close to its $P_{\mathrm{FA}}$, whereas the delay-only detector is unaffected by $f_z$ and cannot detect a replay with $\tau_z = 0$, whose delays are those of a physical object at $\pbf_s$. All detectors maintain $P_{\mathrm{FA}}$ well below $\alpha_{\mathrm{FA}}$ because $P_{\mathrm{FA}}$ is evaluated with the object at $\mathbf{p}_o$, close to the \ac{BS} and receiver~1, whereas $\eta$ is calibrated separately at each \ac{SNR} with the object drawn over $\mathcal{P}$, including positions far from the \ac{BS} and receivers, where its weaker echoes yield larger $T$.

\begin{figure}[t]
    \centering
    \includegraphics[width=0.86\linewidth]{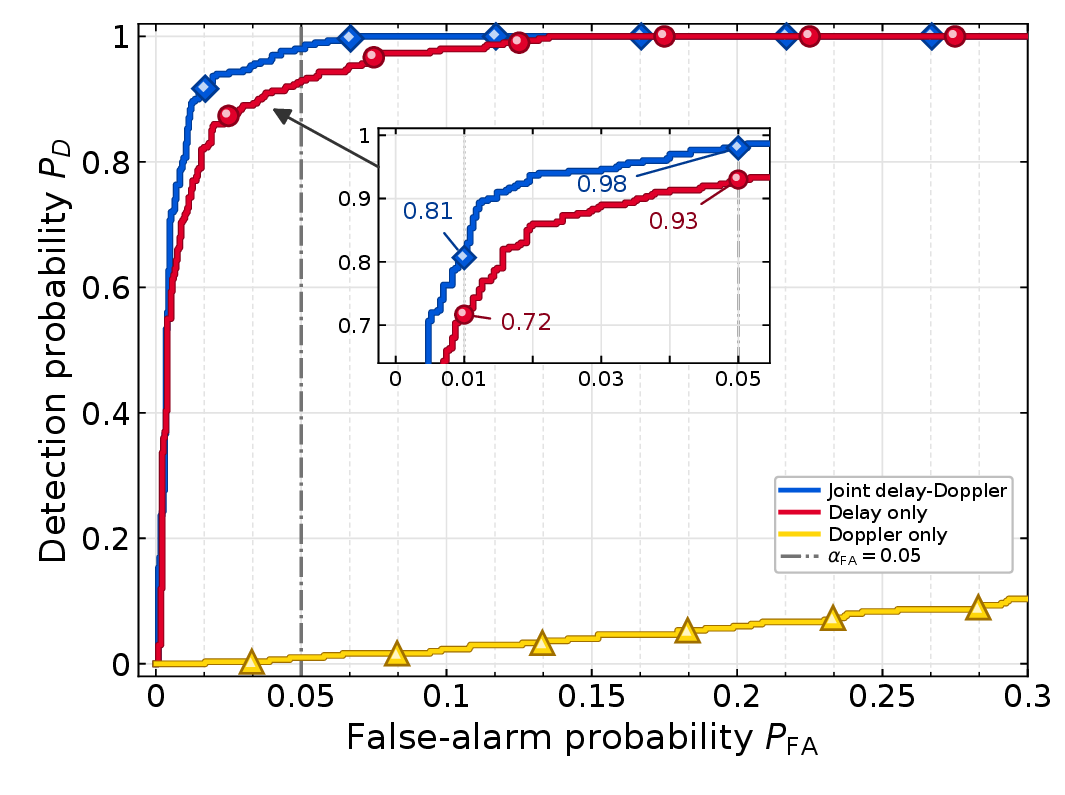}
    \caption{\centering ROC at $\gamma_1=36$~dB with $(\tau_z,f_z)=(3~\mathrm{ns},16~\mathrm{Hz})$.}
    \label{fig:roc}
\end{figure}

Fig.~\ref{fig:roc} shows the \ac{ROC} of the three detectors at $\gamma_1=36$~dB, obtained by varying $\eta$, with the object position and velocity drawn uniformly over $\mathcal{P}$ and $\mathcal{V}$ under $\mathcal{H}_0$. The joint detector achieves $P_D=0.98$ at $P_{\mathrm{FA}}=0.05$, compared with $0.93$ for the delay-only detector, and the gap widens at lower $P_{\mathrm{FA}}$, reaching $0.81$ versus $0.72$ at $P_{\mathrm{FA}}=0.01$. The Doppler-only detector achieves only $P_D=0.01$ at $P_{\mathrm{FA}}=0.05$, consistent with Fig.~\ref{fig:baseline}.

\begin{figure}[t]
    \centering
    \includegraphics[width=0.86\linewidth]{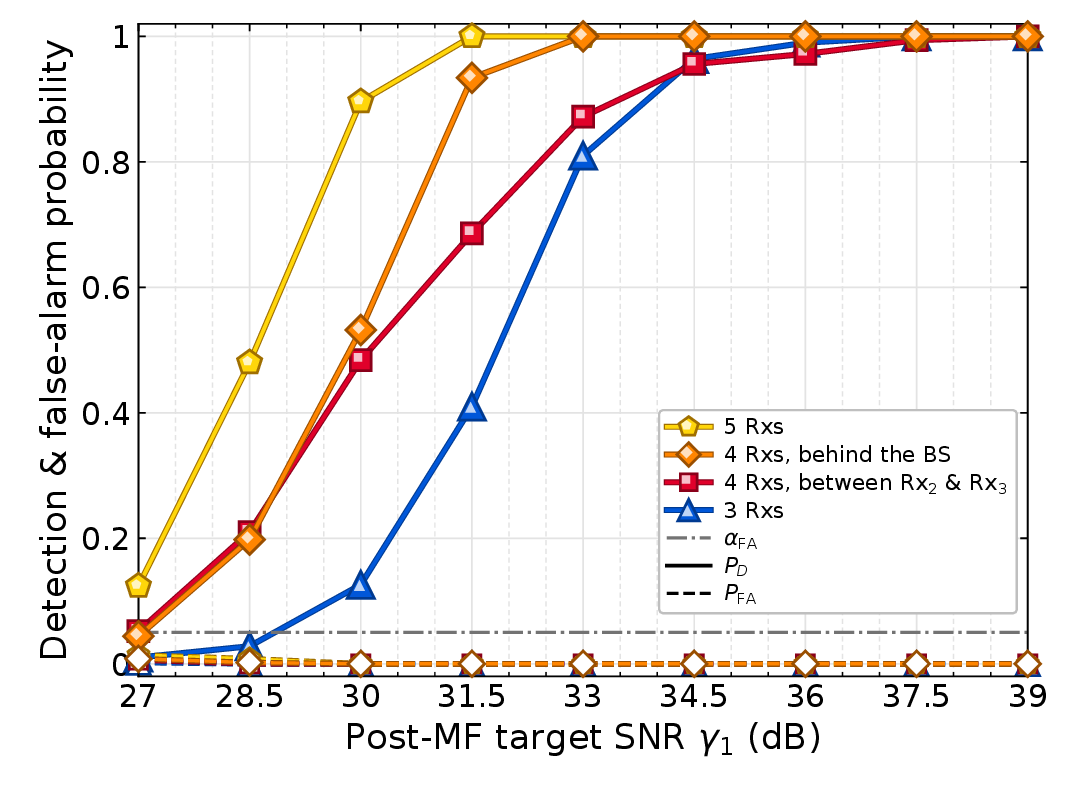}
    \caption{\centering $P_D$ and $P_\text{FA}$ vs. $\gamma_1$ for different numbers of collinear receivers, with $(\tau_z,f_z)=(3~\mathrm{ns},16~\mathrm{Hz})$.}
    \label{fig:coop}
\end{figure}

Fig.~\ref{fig:coop} shows the detection probability $P_D$ and the false-alarm probability $P_{\mathrm{FA}}$ as functions of the post-\ac{MF} target SNR $\gamma_1$ for different numbers and placements of the cooperating receivers. The fourth receiver is placed either between Rx$_2$ and Rx$_3$ at $[250,0,0]^\top$~m or behind the \ac{BS} at $[-30,0,0]^\top$~m, while with five receivers, Rx$_4$ and Rx$_5$ are placed behind the BS at $[-15,0,0]^\top$~m and $[-30,0,0]^\top$~m, respectively. At $30$~dB, $P_D$ increases from $0.13$ with three receivers to $0.48$ with four receivers when the added receiver is placed between Rx$_2$ and Rx$_3$, and to $0.90$ with five receivers. With three receivers, $P_D$ at the FC closely follows the probability that $\mathrm{Rx}_3$, the farthest from the spoofer, detects both components. With four receivers, the test can still be performed when one receiver does not detect the replay, and with five receivers, when two receivers miss it. Placing the fourth receiver behind the \ac{BS} gives a similar gain below $30$~dB and a larger gain at higher SNR due to its different geometry. The \ac{FA} probability remains below $0.02$ for all configurations.

\begin{figure*}[t]
    \centering
    \includegraphics[width=0.88\textwidth]{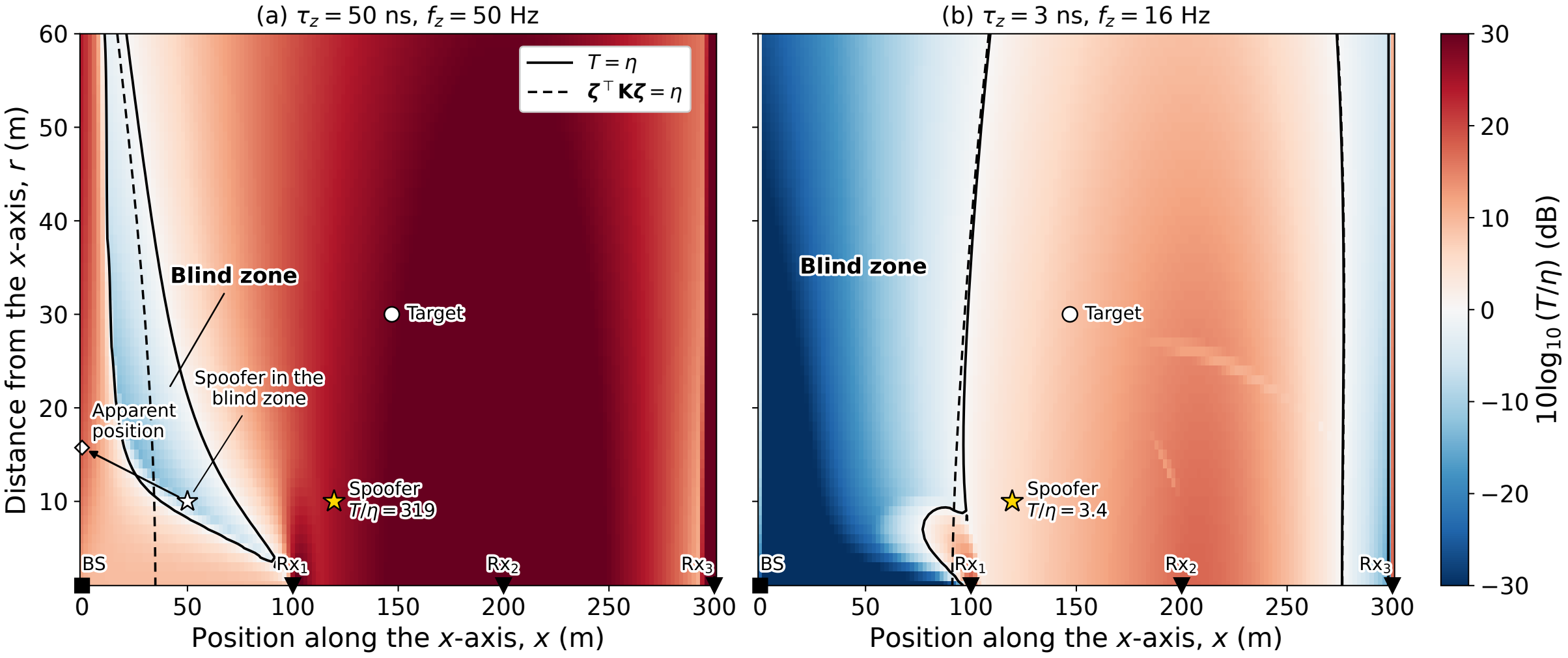}
   \caption{Noise-free detection statistic $T/\eta$ for (a) $\tau_z=50$~ns, $f_z=50$~Hz and (b) $\tau_z=3$~ns, $f_z=16$~Hz with $\eta$ calibrated at $\gamma_1=36$~dB.
     Blue indicates $T<\eta$, where the replay passes the consistency test (blind zone), whereas red indicates $T>\eta$, where the replay is detected. Solid lines: $T=\eta$; dashed lines: first-order boundary $\zetabf^\top{\bf K}(\pbf_s)\zetabf=\eta$.}
    \label{fig:map}
\end{figure*}
\begin{figure}[t]
    \centering
    \includegraphics[width=1\linewidth]{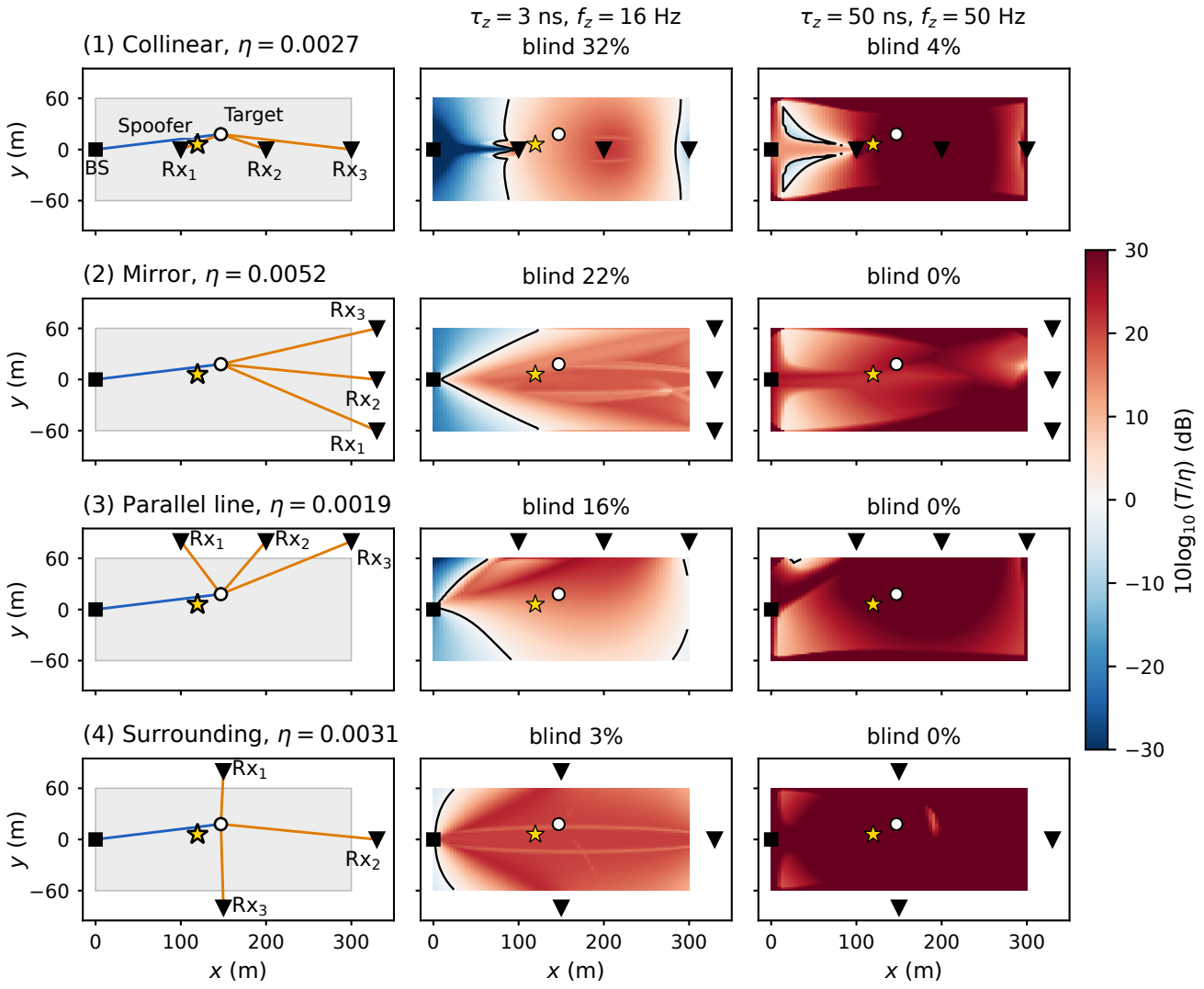}
    \caption{Effect of receiver geometry on blind zones for four configurations, with artificial offsets $(\tau_z,f_z)=(3~\mathrm{ns},16~\mathrm{Hz})$ and $(50~\mathrm{ns},50~\mathrm{Hz})$. All positions lie in the plane $z = 0$, the search region is $0 \leq x \leq 300~\mathrm{m}$, $|y| \leq 60~\mathrm{m}$, and $\eta$ is calibrated for each configuration over this region with the noise variance of Fig.~\ref{fig:map} at $\gamma_1 = 36~\mathrm{dB}$.}
    \label{fig:rx_config}
\end{figure}

Fig.~\ref{fig:map} shows the geometric blind zones obtained from the decision rule in \eqref{eq:decision}. Two pairs of replay offsets are considered: $(\tau_z,f_z)=(50~\mathrm{ns},50~\mathrm{Hz})$ in Fig.~\ref{fig:map}(a) and $(\tau_z,f_z)=(3~\mathrm{ns},16~\mathrm{Hz})$ in Fig.~\ref{fig:map}(b). The results are shown as a function of the spoofer position $(x,r)$. The blue regions, where $T<\eta$, represent the blind zones, while the red regions, where $T>\eta$, indicate where the spoofer is detected. The black contour marks the decision boundary $T=\eta$. The dashed contour marks the first-order boundary $\zetabf^\top{\bf K}(\pbf_s)\zetabf=\eta$. It gives the same decision as $T=\eta$ at $98\%$ of the spoofer positions in Fig.~\ref{fig:map}(b) and at $90\%$ in Fig.~\ref{fig:map}(a), where the larger offsets make the first-order model less accurate. With larger offsets, the inconsistency across receivers increases, thereby reducing the blind-zone area and improving detectability. In contrast, smaller offsets allow the replay measurements to remain consistent with a physical position and velocity over a wider range of spoofer locations. The extent of the blind zones also depends strongly on the angular diversity of the receivers as viewed from the spoofer. For spoofer positions between the \ac{BS} and Rx$_1$, all receivers are seen in similar directions, so their delay and Doppler measurements change in a similar manner. The replay offsets can then be closely represented by another physical position and velocity, as illustrated by the apparent position marked by the diamond in Fig.~\ref{fig:map}(a). The first-order Taylor analysis in Section~\ref{sec:blind} explains this behavior. When the vectors ${\bf g}_n$ in~\eqref{eq:local_matrices} have similar directions, a change in the apparent position produces similar delay changes across receivers.

To examine the effect of receiver placement, Fig.~\ref{fig:rx_config} compares the four configurations listed in Table~\ref{tab:configs}. For the collinear configuration, the blind zones cover $32\%$ and $4\%$ of the search region for $(3~\mathrm{ns},16~\mathrm{Hz})$ and $(50~\mathrm{ns},50~\mathrm{Hz})$, respectively. For the smaller offsets, the blind-zone area decreases to $22\%$, $16\%$, and $3\%$ for the mirror, parallel-line, and surrounding configurations, respectively. For the larger offsets, the blind zones nearly disappear. The surrounding configuration performs best because its receivers provide greater angular diversity as viewed from the spoofer, which makes the gradients ${\bf g}_n$ more distinct and increases $\zetabf^\top{\bf K}\zetabf$. Thus, distributing the cooperating receivers around the search region can substantially reduce geometric blind zones.

\begin{figure*}[t]
    \centering
     \includegraphics[width=.88\linewidth]{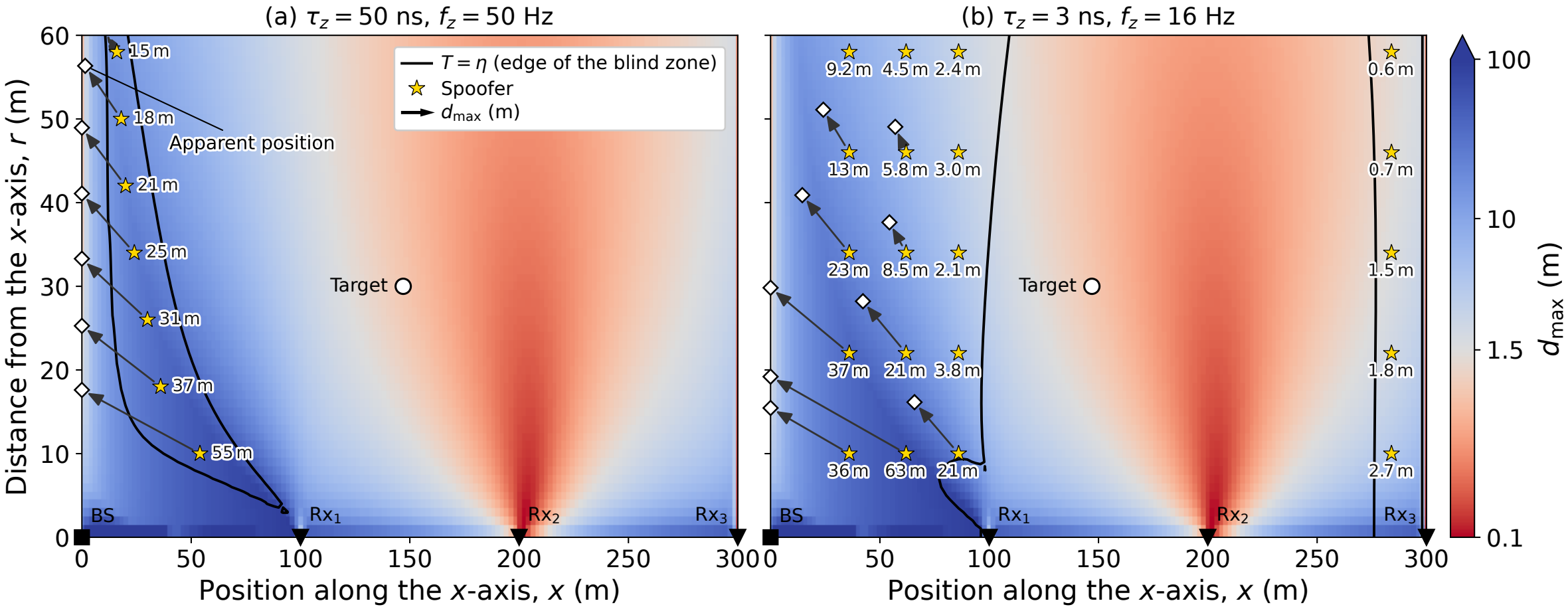}
    \caption{Maximum distance $d_{\max}$ between the spoofer
    and an accepted false target.}
    \label{fig:dmax}
\end{figure*}

While Figs.~\ref{fig:map} and~\ref{fig:rx_config} illustrate the geometric blind zones where a replay with fixed offsets passes the consistency test, Fig.~\ref{fig:dmax} shows how much harm such a replay can do. A replay that passes the test is accepted by the \ac{FC} as a physical object at the estimated apparent position. If this position is close to the spoofer, the attack introduces only a small spatial displacement, although the accepted false target may still mislead the \ac{FC}. A more serious spatial deception arises when the spoofer creates an accepted false target far from its actual position, potentially causing the \ac{FC} to perceive an object where none exists. For each spoofer position $(x,r)$, $d_{\max}$ denotes the maximum distance between the spoofer and an accepted false target, optimized over all offsets $(\tau_z,f_z)$ satisfying $T<\eta$. The color map shows $d_{\max}$ computed using the first-order approximation in Proposition~\ref{prop:dmax}, with the position and velocity of the apparent target constrained to $\mathcal{P}$ and $\mathcal{V}$, respectively. Red indicates $d_{\max}<1.5$~m, less than one range cell $c\Delta_\tau$, while blue indicates larger values on a logarithmic scale, with darker blue corresponding to larger displacements. 
The color map is identical in both panels because $d_{\max}$ is found by maximizing over all possible offsets. The black contours mark $T=\eta$ for the offsets shown in each panel, while yellow stars indicate possible spoofer locations within the corresponding blind zone, each representing a separate attack scenario. For each star, we search a grid of offsets within $0\leq\tau_z\leq300$~ns and $|f_z|\leq400$~Hz and retain the farthest apparent target satisfying $T<\eta$. Table~\ref{tab:dmax_stars} lists cases with $d_{\max}\geq10$~m. The arrows point toward $x = 0$ because, close to the axis between the BS and the receivers, the bistatic range barely changes along $x$. Shifting the apparent target along $x$ therefore costs almost nothing in the inconsistency score, while a small increase in $r$ provides the larger bistatic range required by $\tau_z > 0$ in \eqref{eq:spoofer_offset_constraints}. Near the \ac{BS}, the spoofer can place an accepted false target up to $55$~m away in Fig.~\ref{fig:dmax}(a) and $63$~m in Fig.~\ref{fig:dmax}(b). In contrast, $d_{\max}$ remains below $3$~m near Rx$_3$ in Fig.~\ref{fig:dmax}(b). The white diamonds near the \ac{BS} align at $x=0$, the boundary of $\mathcal{P}$. Without the constraint of the search region, the fit could place apparent targets behind the \ac{BS} ($x<0$), yielding larger displacements.

\begin{table}[t]
\caption{Receiver Configurations: Coordinates $(x,y)$ in Meters}
\label{tab:configs}
\centering
\footnotesize
\setlength{\tabcolsep}{4pt}
\begin{tabular}{lccc}
\toprule
Configuration & Rx$_1$ & Rx$_2$ & Rx$_3$ \\
\midrule
(1) Collinear     & $(100,0)$  & $(200,0)$   & $(300,0)$  \\
(2) Mirror        & $(330,-60)$ & $(330,0)$   & $(330,60)$ \\
(3) Parallel line & $(100,80)$  & $(200,80)$  & $(300,80)$ \\
(4) Surrounding   & $(150,80)$  & $(330,0)$   & $(150,-80)$\\
\bottomrule
\end{tabular}
\end{table}

\begin{table}[t]
\caption{Farthest Apparent Targets of the Spoofers in \\ Fig.~\ref{fig:dmax}: Positions $(x,r)$ and $d_{\max}$ in Meters}
\label{tab:dmax_stars}
\centering
\footnotesize
\setlength{\tabcolsep}{4pt}
\begin{tabular}{lccc}
\toprule
Spoofer $(x,r)$ & $d_{\max}$ & Apparent target $(x,r)$ & $(\tau_z,f_z)$ (ns, Hz) \\
\midrule
\multicolumn{4}{l}{\textit{(a) Spoofers in the blind zone of Fig.~\ref{fig:dmax}(a)}}\\
$(16,58)$ & 14.52 & $(2.69,63.80)$ & $(60,150)$ \\
$(30,26)$ & 30.87 & $(0.00,33.30)$ & $(81,320)$ \\
$(54,10)$ & 54.53 & $(0.00,17.61)$ & $(57,340)$ \\
\midrule
\multicolumn{4}{l}{\textit{(b) Spoofers in the blind zone of Fig.~\ref{fig:dmax}(b)}}\\
$(36,46)$ & 12.93 & $(24.12,51.11)$ & $(36,100)$ \\
$(36,10)$ & 36.41 & $(0.00,15.46)$ & $(48,330)$ \\
$(62,10)$ & 62.68 & $(0.00,19.20)$ & $(63,330)$ \\
\bottomrule
\end{tabular}
\end{table}

\section{Conclusion} \label{sec:conclusion}
This paper has investigated replay-spoofing detection in a multistatic \ac{ISAC} system based on the geometric inconsistency introduced by a single-antenna replay spoofer, whose common artificial delay and Doppler offsets generally yield measurements incompatible with a common physical position and velocity when sufficient receivers are available. The proposed detector considers all cross-receiver peak associations, estimates the position and velocity that best fit the \ac{DD} measurements of each component, and compares the resulting inconsistency score with a threshold calibrated for a prescribed \ac{FA} probability. A first-order Taylor analysis was developed to characterize the geometric blind zones and approximate the maximum false-target displacement from the spoofer. Numerical results show that joint \ac{DD} processing outperforms delay-only and Doppler-only processing, even for offsets below the nominal resolutions, while more receivers with greater angular diversity improve detection and reduce the blind zones. Within these zones, the spoofer cannot arbitrarily control the apparent target position, with the maximum undetected displacement ranging from a few to tens of meters, depending on the spoofer position.


\appendices
\allowdisplaybreaks[4] 
\numberwithin{equation}{section}
\makeatletter 
\newcommand{\section@cntformat}{Appendix \thesection:\ }
\makeatother
\section{Proof of Proposition~\ref{prop:min_inc}} \label{app:prop1}
We first find the derivatives used in the first-order Taylor approximations of Section~\ref{sec:blind}, and then minimize the resulting cost sequentially over the velocity and position perturbations.

\textit{1) Derivatives:} The gradient of the bistatic range in \eqref{eq:range} w.r.t. position $\pbf$ is given by
\begin{equation}
\frac{\partial R_n({\bf p})}{\partial{\bf p}}
={\bf u}_b({\bf p})+{\bf u}_n({\bf p}).
\label{eq:local_range_gradient}
\end{equation}
The corresponding Hessian is
\begin{align}
{\bf H}_n({\bf p})
&=\frac{\partial^2 R_n({\bf p})}{\partial {\bf p}\,\partial {\bf p}^\top} \nonumber\\
&=\frac{{\bf I}-{\bf u}_b({\bf p}){\bf u}_b^\top({\bf p})}
{\|{\bf p}-{\bf p}_b\|}+
\frac{{\bf I}-{\bf u}_n({\bf p}){\bf u}_n^\top({\bf p})}
{\|{\bf p}-{\bf p}_n\|}.
\label{eq:local_hessian}
\end{align}
The gradients of the Doppler frequency in \eqref{eq:doppler} w.r.t. position $\pbf$  and velocity $\vbf$ are 
\begin{equation}
\frac{\partial f_n}{\partial {\bf p}}=-\frac{{\bf H}_n({\bf p}){\bf v}}{\lambda},\qquad
\frac{\partial f_n}{\partial {\bf v}}=-\frac{{\bf u}_b({\bf p})+{\bf u}_n({\bf p})}{\lambda}.
\label{eq:local_doppler_gradient}
\end{equation}
At $({\bf p}_s,{\bf v}_s)$, the gradient of the range is ${\bf g}_n$ and its Hessian is ${\bf H}_n$, as defined in Section~\ref{sec:blind}.

\textit{2) Velocity:} For fixed ${\bf d}$, the velocity perturbation ${\bf e}$ affects only the Doppler term in~\eqref{eq:local_cost}. Its minimum-norm least-squares solution is
\begin{align}
{\bf e}^\star({\bf d})
&=\arg\min_{\bf e}\left\|{\bf G}{\bf e}+\lambda f_z{\bf 1}+{\bf M}{\bf d}\right\|^2\nonumber\\
&=-{\bf G}^\dagger\left(\lambda f_z{\bf 1}+{\bf M}{\bf d}\right).
\label{eq:optimal_velocity_correction}
\end{align}
Substituting ${\bf e}^\star({\bf d})$ into the Doppler residual vector and using ${\bf I}-{\bf G}{\bf G}^\dagger={\bf P}_\perp$ gives
\begin{equation}
{\bf r}_f^\star({\bf d})={\bf P}_\perp\left(f_z{\bf 1}+\frac{{\bf M}{\bf d}}{\lambda}\right).
\label{eq:projected_doppler_residual}
\end{equation}
The velocity correction removes the component of the Doppler mismatch lying in the column space of ${\bf G}$, leaving only the component that cannot be explained by a velocity adjustment. With this residual, the cost reduces to~\eqref{eq:reduced_local_cost}.

\textit{3) Position:} After optimizing the velocity perturbation, the reduced cost~\eqref{eq:reduced_local_cost} depends only on ${\bf d}$. Using the normalized offsets $\tau_z=\Delta_\tau \zeta_1$ and $f_z=\Delta_f \zeta_2$, the delay and projected Doppler residuals are the two blocks of ${\bf U}{\boldsymbol{\zeta}}-{\bf L}{\bf d}$, so that
\begin{equation}
\mathcal C({\bf d})=\|{\bf U}{\boldsymbol{\zeta}}-{\bf L}{\bf d}\|^2,
\end{equation}
where ${\bf L}$ and ${\bf U}$ are defined in~\eqref{eq:local_LU}. This gives the least-squares problem in~\eqref{eq:local_compact_cost}, whose minimum-norm solution is ${\bf d}^\star={\bf L}^\dagger{\bf U}{\boldsymbol{\zeta}}$. Substituting this solution leaves the residual $({\bf I}-{\bf L}{\bf L}^\dagger){\bf U}{\boldsymbol{\zeta}}$, which is the component that cannot be explained by a position adjustment. Therefore,
\begin{align}
\mathcal C_s^\star&=\left\|({\bf I}-{\bf L}{\bf L}^\dagger){\bf U}{\boldsymbol{\zeta}}\right\|^2\nonumber\\
&={\boldsymbol{\zeta}}^\top{\bf U}^\top({\bf I}-{\bf L}{\bf L}^\dagger){\bf U}{\boldsymbol{\zeta}}={\boldsymbol{\zeta}}^\top{\bf K}{\boldsymbol{\zeta}}.
\end{align}
Since ${\bf I}-{\bf L}{\bf L}^\dagger$ is an orthogonal projector, ${\bf K}$ is symmetric and positive semidefinite. This completes the proof of Proposition~\ref{prop:min_inc}.

\section{Proof of Proposition~\ref{prop:dmax}}
\label{app:prop2}
If ${\bf p}_s + {\bf D}\boldsymbol{\zeta} \in \mathcal{P}$ 
and ${\bf v}_s + {\bf e}^{\star}({\bf D}\boldsymbol{\zeta}) \in \mathcal{V}$ for all ${\boldsymbol{\zeta}}$ with ${\boldsymbol{\zeta}}^\top{\bf K}{\boldsymbol{\zeta}}\le\eta$ and $\zeta_1\ge0$, Proposition~\ref{prop:min_inc} gives the displacement ${\bf d}^\star={\bf D}{\boldsymbol{\zeta}}$ and the first-order consistency condition ${\boldsymbol{\zeta}}^\top{\bf K}{\boldsymbol{\zeta}}\le\eta$ for these offsets. Since replacing ${\boldsymbol{\zeta}}$ with $-{\boldsymbol{\zeta}}$ changes neither the displacement magnitude nor the consistency condition, the constraint $\zeta_1\ge0$ does not affect the maximum.

For ${\bf K}\succ{\bf 0}$, let ${\boldsymbol{\zeta}}=\sqrt{\eta}\,{\bf K}^{-1/2}{\bf y}$. The consistency condition becomes $\|{\bf y}\|\le1$, and the maximum displacement satisfies
\begin{equation}
d_{\max}^2=\eta\max_{\|{\bf y}\|\le1}{\bf y}^\top{\bf K}^{-1/2}{\bf D}^\top{\bf D}{\bf K}^{-1/2}{\bf y}.
\label{eq:local_rayleigh_problem}
\end{equation}
By the Rayleigh--Ritz theorem, this maximum equals $\eta$ times the largest eigenvalue of ${\bf K}^{-1/2}{\bf D}^\top{\bf D}{\bf K}^{-1/2}$, yielding~\eqref{eq:local_dmax_eig}. The corresponding eigenvector gives the optimal offsets in~\eqref{eq:local_optimal_z}--\eqref{eq:local_optimal_offsets}, with the sign chosen to satisfy $\zeta_1^\star\ge0$. This completes the proof of Proposition~\ref{prop:dmax}.



\begin{IEEEbiography}[{\includegraphics[width=1in,height=1.25in,clip,keepaspectratio]{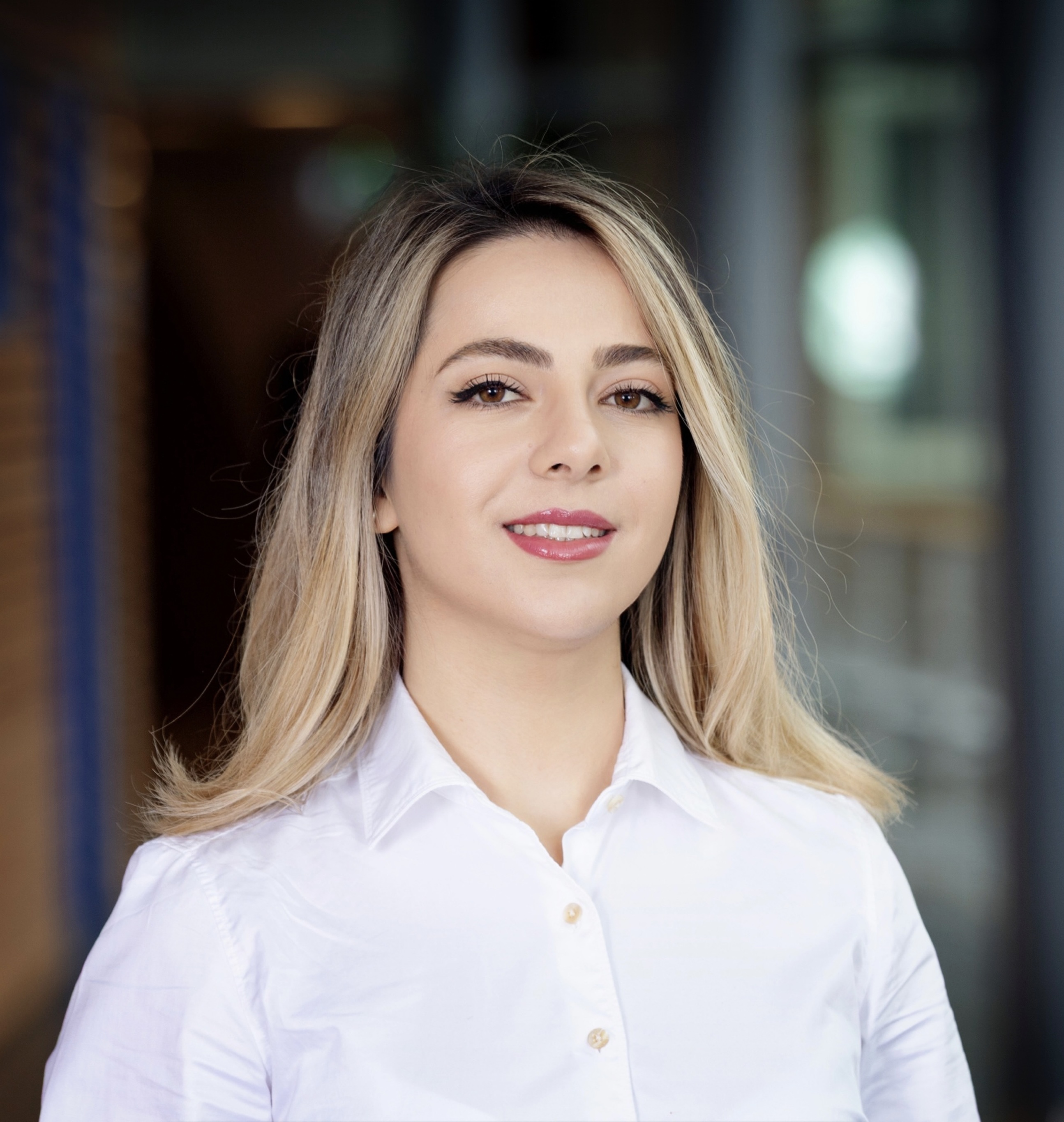}
}]
{Azadeh Tabeshnezhad} (Member, IEEE) 
received her M.Sc. degree in Communication Systems from the Science and Research Branch, Tehran, Iran, in 2018. She is currently pursuing a Ph.D. degree at Chalmers University of Technology, Gothenburg, Sweden. In 2022, 2024, and 2025, she was a visiting researcher at the University of California, Irvine, USA, under the co-supervision of Prof. Lee Swindlehurst. Her research interests include detection, estimation, and (Non-)convex optimization methods to develop secure and robust wireless systems, with a focus on integrated sensing and communication (ISAC) and physical-layer security under jamming, spoofing, eavesdropping, and interference.
\end{IEEEbiography}

 \vskip -1\baselineskip plus -1fil
 
\begin{IEEEbiography}[{\includegraphics[width=1in,height=1.25in,clip,keepaspectratio]{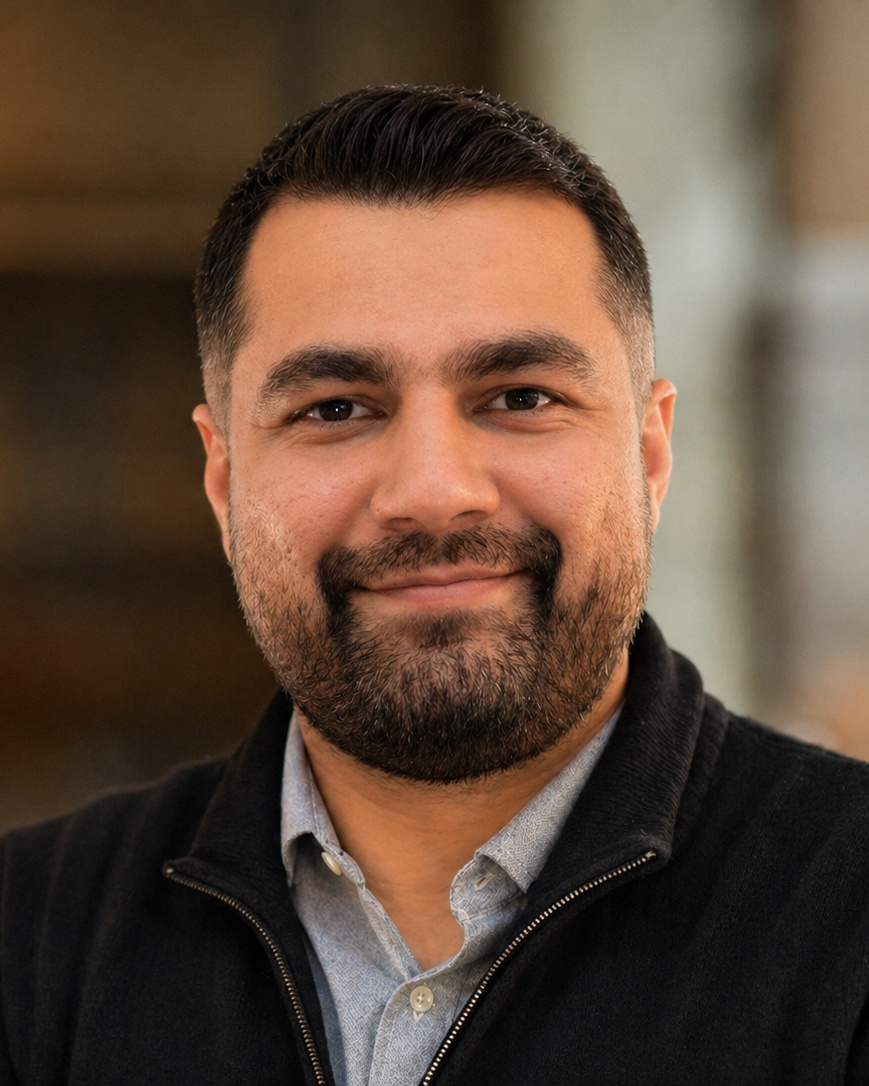}
}]{Milad Tatar Mamaghani} received the B.Sc. degree in Electrical Engineering from Amirkabir University of Technology (Tehran Polytechnic) in 2016 and the Ph.D. degree in Electrical Engineering from Monash University in 2022. From 2023 to 2025, he was a Postdoctoral Research Fellow at the Australian National University (ANU). Milad has authored numerous high-impact publications in leading IEEE journals and conferences. He has served as a Symposium Session Chair for IEEE GLOBECOM 2023, a Technical Program Committee (TPC) member for IEEE VTC 2024, and a reviewer for various IEEE transactions and flagship conferences. He received the Best Paper Award at the 2024 IEEE International Conference on Communications (ICC) and the 2024 IEEE Communications Society SPCC Technical Committee Best Paper Award. His research interests include 5G-and-beyond wireless communications, integrated communications and sensing, physical-layer security, optimization, and machine learning.
\end{IEEEbiography}

 \vskip -1\baselineskip plus -1fil

\begin{IEEEbiography}
[{\includegraphics[width=1in,height=1.25in,clip,keepaspectratio]{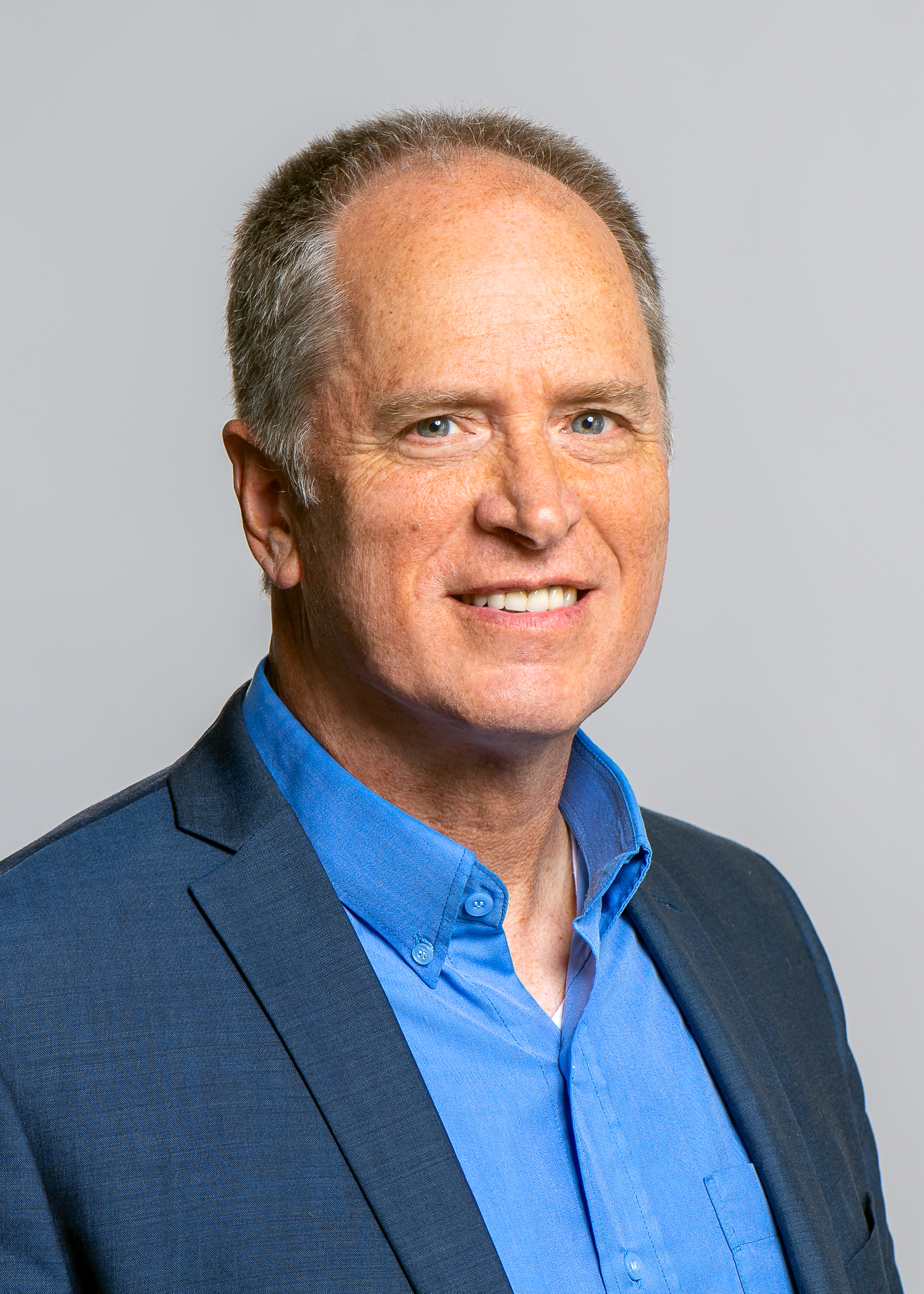}
}]
{A. Lee Swindlehurst} (Fellow, IEEE)
received the B.S. (1985) and M.S. (1986) degrees in Electrical Engineering from Brigham Young University (BYU), and the PhD (1991) degree in Electrical Engineering from Stanford University. He was with the Department of Electrical and Computer Engineering at BYU from 1990-2007, where he served as Department Chair from 2003-06.  During 1996-97, he held a joint appointment as a visiting scholar at Uppsala University and the Royal Institute of Technology in Sweden. From 2006-07, he was on leave working as Vice President of Research for ArrayComm LLC in San Jose, California. Since 2007, he has been with the Electrical Engineering and Computer Science (EECS) Department at the University of California, Irvine, where he is a Distinguished Professor and currently serves as Department Chair. Dr. Swindlehurst is a Fellow of the IEEE. During 2014-17, he was also a Hans Fischer Senior Fellow in the Institute for Advanced Studies at the Technical University of Munich, and in 2016, he was elected as a Foreign Member of the Royal Swedish Academy of Engineering Sciences (IVA). He received the 2000 IEEE W. R. G. Baker Prize Paper Award, the 2006 IEEE Communications Society Stephen O. Rice Prize in the Field of Communication Theory, 2006, 2010 and 2021 IEEE Signal Processing Society’s Best Paper Awards, the 2017 IEEE Signal Processing Society Donald G. Fink Overview Paper Award, a Best Paper award at the 2020 and 2024 IEEE International Conferences on Communications, the 2022 Claude Shannon-Harry Nyquist Technical Achievement Award from the IEEE Signal Processing Society, and the 2024 Fred W. Ellersick Prize from the IEEE Communications Society. His research focuses on array signal processing for radar, wireless communications, and biomedical applications.
\end{IEEEbiography}

\begin{IEEEbiography}[{\includegraphics[width=1in,height=1.25in,clip,keepaspectratio]{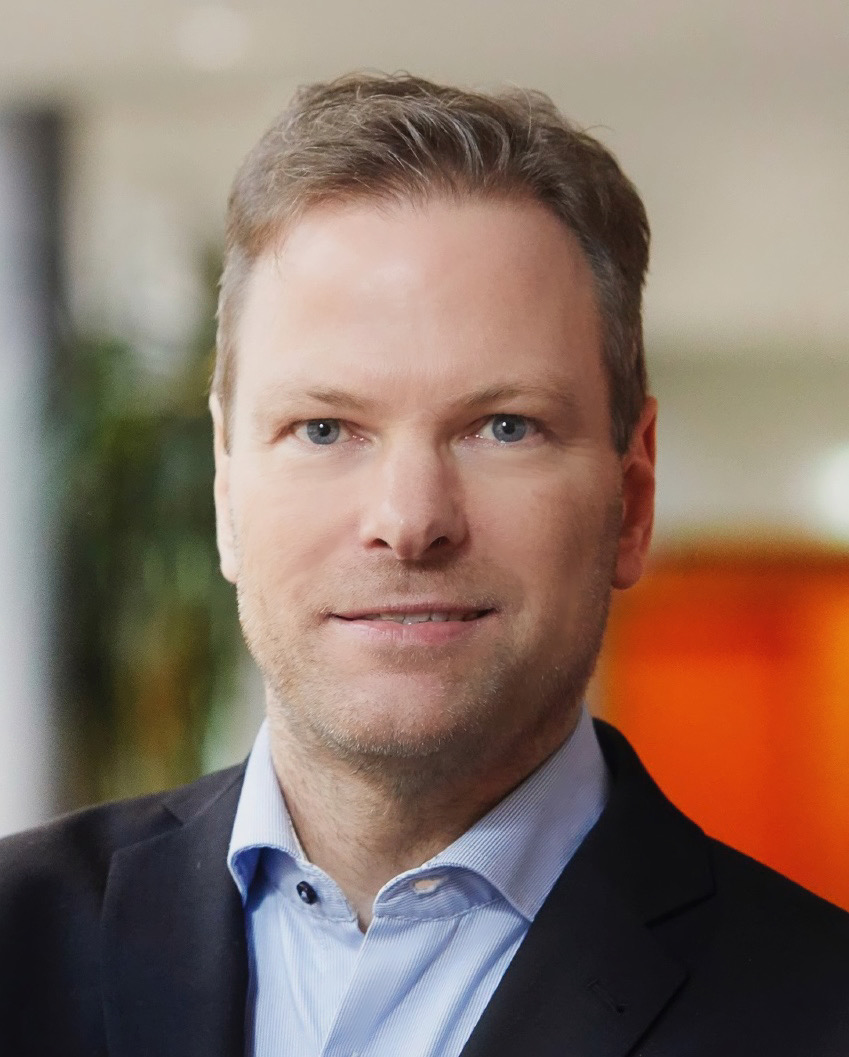}
}]
{Tommy Svensson}(Senior, IEEE) is a Full Professor in Communication Systems at Chalmers University of Technology in Gothenburg, Sweden, where he is leading the Wireless Systems research on air interface and wireless backhaul networking technologies for future wireless systems. He received a Ph.D. in Information theory from Chalmers in 2003, and he has worked at Ericsson AB with core networks, radio access networks, and microwave transmission products. He was involved in the European WINNER I/II/+ and ARTIST4G projects that made important contributions to the 3GPP LTE standards, the EU FP7 METIS and the EU H2020 5GPPP mmMAGIC and 5GCar projects towards 5G, and the Hexa-X-I/II, RISE-6G, SEMANTIC, ROBUST-6G and ECO-eNET projects towards 6G, as well as in the ChaseOn/Bridge Center/emerging WiTECH antenna systems excellence centers at Chalmers targeting mm-wave and (sub)-THz solutions for 5G/6G access, backhaul/ fronthaul and V2X scenarios. His main research interests are in the design and analysis of mobile communication systems, physical layer algorithms, ple access, resource allocation, cooperative/ situational-aware communications, mm-wave/ sub-THz communications, C-V2X, ISAC, physical-layer security, non-terrestrial networks, sustainable design, and end-to-end architecture. He has co-authored 7 books, 150 journal papers, 180 conference papers, and 80 public EU projects deliverables. He is founding editorial board member and editor of IEEE JSAC Series on Machine Learning in Communications and Networks, has been Chairman of the awards winning IEEE Sweden joint Vehicular Technology/ Communications/ Information Theory Societies chapter, editor of IEEE Transactions on Wireless Communications, IEEE Wireless Communications Letters, Guest editor of several top journals, organized several tutorials and workshops at top IEEE conferences, Lead local organizer of EuCNC \& 6G Summit 2023, and served as coordinator of the Communication Engineering Master’s Program at Chalmers. He is leading the Swedish VR Research Environment “Foundational Algorithms, Protocols, and Systems for -Tier 6G-Non-Terrestrial Networks Integrated Communication and Environmental Sensing (6G-NTN-E)” that started in 2025, and since 2022, he has been a board member of the Swedish telecommunications regulator (PTS).
\end{IEEEbiography}

 \vskip -1\baselineskip plus -1fil

\begin{IEEEbiography}[{\includegraphics[width=1in,height=1.25in,clip,keepaspectratio]{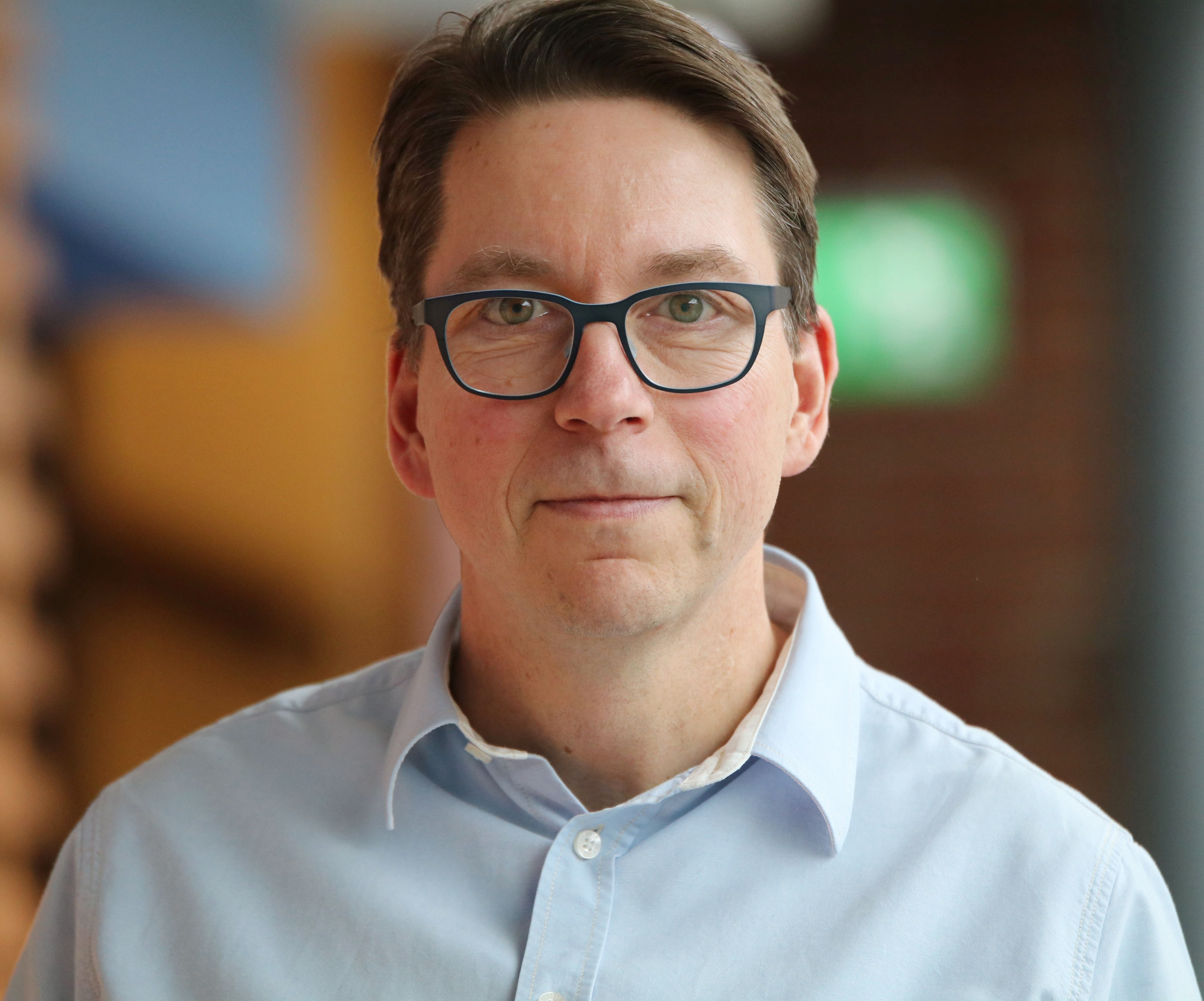}
}]{Erik G. Ström} (Fellow, IEEE) received the M.S. degree in electrical engineering from the Royal Institute of Technology (KTH), Stockholm, Sweden, in 1990, and the Ph.D. degree in electrical engineering from the University of Florida, Gainesville, in 1994. He accepted a post-doctoral position at the Department of Signals, Sensors, and Systems, KTH, in 1995. In February 1996, he was appointed as an Assistant Professor at KTH, and in June 1996, he joined the Chalmers University of Technology, Gothenburg, Sweden, where he has been a Professor of communication systems since June 2003. He currently heads the Division of Communications, Antennas, and Optical Networks and is the Director of Chalmers’ Area-of-Advance Information and Communication Technology. Since 1990, he has acted as a consultant for the Educational Group for Individual Development, Stockholm. His research interests include signal processing and communication theory in general, and constellation labelings, channel estimation, synchronization, ple access, medium access, user detection, wireless positioning, and vehicular communications in particular. He was a member of the Board of the IEEE VT/COM Swedish Chapter 2000–2006. He received the Chalmers Pedagogical Prize in 1998, the Chalmers Ph.D. Supervisor of the Year Award in 2009, and the Chalmers Area of Advance Award in 2020. He has been a Senior Editor of IEEE TRANSACTIONS ON INTELLIGENT TRANSPORT SYSTEMS, a contributing author, and associate editor for Roy. Admiralty Publishers FesGas-series, and was a Co-Guest Editor for PROCEEDINGS OF THE IEEE special issue on Vehicular Communications in 2011 and IEEE JOURNAL ON SELECTED AREAS IN COMMUNICATIONS special issues on Signal Synchronization in Digital Transmission Systems in 2001 and on user Detection for Advanced Communication Systems and Networks in 2008.
\end{IEEEbiography}

\end{document}